\documentclass[hidelinks,onefignum,onetabnum]{siamart251216}

\usepackage{lipsum}
\usepackage{amsfonts}
\usepackage{graphicx}
\usepackage{epstopdf}
\usepackage{algorithmic}
\usepackage{mathrsfs}
\usepackage{bm}
\usepackage{algorithm}
\usepackage{float}
\usepackage{comment}
\usepackage{enumitem}

\newcommand{\norm}[1]{\left\Vert#1\right\Vert}

\newcommand{\E}{\mathbb{E}}

\newcommand{\R}{\mathbb{R}}

\newcommand{\var}[1]{\mathrm{Var}\left(#1\right)}
\newcommand{\dd}{\mathrm{d}}
\newcommand{\p}{\mathbb{P}}
\newcommand{\1}{\mathbf{1}}

\newsiamremark{remark}{Remark}
\newsiamthm{assumption}{Assumption}

\headers{Why QMC Can Remain Effective in SDE Simulation}{Du Ouyang and Xiaoqun Wang}

\title{Why Quasi-Monte Carlo Can Remain Effective in SDE Simulation: An Effective Dimension Perspective\thanks{Submitted to the editors DATE.
\funding{This work was funded by the National Science Foundation of China (No. 72571153). }}}

\author{Du Ouyang\thanks{Department of Mathematical Sciences, Tsinghua University, Beijing 100084, People's Republic of China  
  (\email{duouyang99@outlook.com}).}\and Xiaoqun Wang\thanks{Department of Mathematical Sciences, Tsinghua University, Beijing 100084, People's Republic of China  
  (\email{wangxiaoqun@mail.tsinghua.edu.cn}).}
}

\usepackage{amsopn}

\ifpdf
\hypersetup{
  pdftitle={Understanding QMC Performance in SDE Simulation},
  pdfauthor={D. Ouyang and X. Wang}
}
\fi
\newsiamremark{example}{Example}

\begin{document}

\maketitle

% REQUIRED
\begin{abstract}
We consider the computation of the expectation $\E[f(X_T)]$ using quasi-Monte Carlo (QMC) methods, where $X_T$ denotes the terminal value of the solution to a stochastic differential equation (SDE) and $f$ is a given function. We approximate $X_T$ by its Euler--Maruyama (EM) approximation $\widetilde X_T$, computed on a time grid with $m$ time steps. After standardizing the Brownian increments, $ f(\widetilde X_T)$ can be represented as a deterministic function of independent standard Gaussian variables. Its nominal dimension grows with $ m$ and can therefore become very large when a fine time discretization is required. This may deteriorate the performance of QMC. In practice, however, QMC performance often remains stable as $ m$ increases. This paper explains this apparent discrepancy from an effective dimension perspective.  Under suitable smoothness assumptions on the coefficients and $ f$, we prove that, for each fixed order of components in ANOVA decomposition of $ f(\widetilde X_T)$, the corresponding variance contribution converges at the rate $O(m^{-1/2})$ to the variance of the associated Wiener--It\^o chaos component of $f(X_T)$. This implies that the superposition effective dimension of $ f(\widetilde X_{T})$ remains bounded for all sufficiently large $m$. We further prove that its ANOVA mean dimension converges at the same rate $O(m^{-1/2})$ to a finite limit characterized by the Malliavin derivative of $f(X_T)$. These convergence results remain valid under substantially weaker regularity assumptions, albeit without a universal convergence rate. These results demonstrate Wiener--It\^o chaos and Malliavin calculus as powerful tools for analysing the effective dimension of the integrand induced by EM discretizations. Numerical experiments show that randomized QMC methods outperform Monte Carlo and remain stable as $m $ increases.
\end{abstract}

% REQUIRED
\begin{keywords}
Quasi-Monte Carlo, Euler--Maruyama scheme, ANOVA decomposition, Effective dimension, Malliavin calculus.
\end{keywords}

\begin{MSCcodes}
65C05, 65C30, 60H07
\end{MSCcodes}

\section{Introduction}

Expectations determined by solutions of stochastic differential equations
(SDEs) arise in many problems in computational finance and machine learning.
Representative examples include the valuation of European options under
risk-neutral models \cite{glasserman2004} and the evaluation of
continuous-time reinforcement-learning criteria \cite{wang2020a}.  They both require the
computation of expectations determined by SDE solutions.  Motivated by these applications, our objective is
to compute the expectation $\E[f(X_T)]$ for a given function
$f:\R^d\to\R$. Here, $ X_T$ is the terminal state of the $d$-dimensional SDE
\begin{equation}\label{eq: sde}
    \dd X_t
    =
    b(t,X_t)\dd t
    +
    \sigma(t,X_t)\dd W_t,
    \qquad
    X_0=x_0,
    \qquad
    t\in[0,T],
\end{equation}
where $\{W_t\}_{t\in[0,T]}$ is a $d$-dimensional standard Brownian motion on
a filtered complete probability space
$(\Omega,\mathcal F,\{\mathcal F_t\}_{t\in[0,T]},\mathbb P)$ satisfying the
usual conditions. The drift and diffusion coefficients are
$b:[0,T]\times\R^d\to\R^d$ and
$\sigma:[0,T]\times\R^d\to\R^{d\times d}$, respectively.

For a general SDE without an explicit solution, computing \(\E[f(X_T)]\) involves two approximation stages. First, approximate \(X_T\) by the Euler--Maruyama (EM) scheme \(\widetilde X_{T}\). Second, approximate \(\E[f(\widetilde X_{T})]\) by numerical integration.  Let $ \mathscr{G}:=\{0=t_0<t_1<\dots<t_m=T\}$ be a time grid on $[0,T]$. The
EM approximation $ \widetilde X$ of the solution of \eqref{eq: sde} \cite{kloeden1992numerical} is defined recursively by
\begin{equation}
\label{eq:intro-em-recursion}
    \widetilde X_{t_{k+1}}
    =\widetilde X_{t_k}+b(t_k,\widetilde X_{t_k})\Delta t_{k+1}
     +\sigma(t_k,\widetilde X_{t_k})\Delta W_{t_{k+1}},
    \qquad \widetilde X_{t_0}=x_0,
\end{equation}
where $ \Delta t_{k+1} = t_{k+1} - t_{k} $ and $\Delta W_{t_{k+1}}:=W_{t_{k+1}}-W_{t_{k}}$, $k=0,\ldots,m-1$.   It remains to approximate $ \E[f(\widetilde X_{t_m})]$.

To display the integration variables explicitly, let
$\bm z=(z_1,\ldots,z_m)\in\mathbb R^{dm}$, with each
$z_i\in\mathbb R^d$, and define
$\widetilde X_{t_k}(\bm z)$ recursively by
\begin{equation}
\label{eq:intro-em-gaussian}
    \widetilde X_{t_{k+1}}(\bm z)
    =\widetilde X_{t_k}(\bm z)
     +b\bigl(t_k,\widetilde X_{t_k}(\bm z)\bigr)\Delta t_{k+1}
     +\sigma\bigl(t_k,\widetilde X_{t_k}(\bm z)\bigr)\sqrt{\Delta t_{k+1}}\,z_{k+1}, 
\end{equation}
for $k=0,\ldots,m-1$, with
$\widetilde X_{t_0}(\bm z)=x_0$.  Set $ Z_i:=\Delta W_{t_i}/\sqrt{\Delta t_i},\ i=1,\ldots,m,\ \bm Z:=(Z_1,\ldots,Z_m).$
Then the $Z_i$ are independent $N(0,I_d)$ random vectors, and the recursion in
\eqref{eq:intro-em-gaussian} gives the pathwise identity
$\widetilde X_{t_k}(\bm Z)=\widetilde X_{t_k}$.  The deterministic function
of the standardized Gaussian increments is therefore
\begin{equation}
\label{eq:intro-em-payoff}
    F^{(m)}(\bm z):=f\bigl(\widetilde X_{t_m}(\bm z)\bigr),
    \qquad \bm z\in\mathbb R^{dm},
\end{equation}
and $F^{(m)}(\bm Z)=f(\widetilde X_{t_m})$.
Consequently,
\[
    \E[f(\widetilde X_{t_m})] = \int_{\R^{dm}} F^{(m)}(\bm z) 
      \varphi(\bm z)\,\dd\bm z
    =\int_{(0,1)^{dm}}F^{(m)}(\Phi^{-1}(\bm u))\,\dd\bm u,
\]
where $\varphi(x)$ is the standard Gaussian density, $ \Phi$ is the standard Gaussian cumulative distribution function, and $\Phi^{-1}$ is its inverse acting on $ \bm u$ componentwise. To numerically compute $ \E[f(\widetilde X_{t_m})]$, consider the following estimator based on a point set $P_N=\{\bm y_1,\ldots,\bm y_N\}\subset(0,1)^{dm}$:
\begin{equation}\label{eq: quadrature}
    Q_N(F^{(m)}\circ \Phi^{-1}):=\frac{1}{N}\sum_{n=1}^N F^{(m)}(\Phi^{-1}(\bm y_n)).
\end{equation}

Whereas Monte Carlo (MC) methods construct $P_N$ from independent uniformly distributed random points and have the root mean square error (RMSE) $O(N^{-1/2})$, QMC methods use deterministic point sets designed to have small
star discrepancy, which is defined by $ D_N^*(P_N)
    :=\sup_{\bm a\in[0,1]^{dm}}
      \left|\frac{1}{N}\sum_{n=1}^N
      \1_{[0,\bm a)}(\bm y_n)
      -\prod_{j=1}^{dm} a_j\right|.$
Low discrepancy point sets can attain
$D_N^*(P_N)=O(N^{-1}(\log N)^{dm-1})$
\cite{dick2010,faure1982discrepance,halton1960efficiency,Niederreiter1992,owen2013,sobol1967distribution}.  If
$F^{(m)}\circ\Phi^{-1}$ has finite Hardy--Krause variation $ V_{\textrm{HK}}(F^{(m)}\circ \Phi^{-1})$, then the
Koksma--Hlawka inequality \cite{Hlawka1972} gives
\begin{equation}
\label{eq:intro-koksma-hlawka}
    \left|Q_N(F^{(m)}\circ \Phi^{-1})
    -\int_{[0,1]^{dm}}F^{(m)}(\Phi^{-1}(\bm y))\,\dd\bm y\right|
    \le V_{\rm HK}(F^{(m)}\circ\Phi^{-1})D_N^*(P_N).
\end{equation}
and hence, for fixed $m$, the QMC error is $O(N^{-1}(\log N)^{dm})$, which is asymptotically better than the MC rate $ O(N^{-1/2})$. Randomized QMC (RQMC) randomizes a low discrepancy point set so that every
randomized point is uniformly distributed while the point set retains its
low discrepancy properties
\cite{gerb2015,LEcuyer2000,lecu2002,owen1995,owen1997b,owen2008,sloan1994}.

In the present Gaussian setting, however, the inverse transformation
$\Phi^{-1}$ may introduce singularities near the boundary of the unit
cube.  Consequently,
$V_{\rm HK}(F^{(m)}\circ\Phi^{-1})$ may not be finite, and the classical
Koksma--Hlawka inequality does not directly provide a QMC convergence rate.  To deal with this unbounded integrand issue, Owen \cite{owen2006a} and Ouyang et al. \cite{ouyang2024achieving} established nearly first-order QMC convergence, namely $O(N^{-1+\varepsilon})$ for every $\varepsilon>0$, under suitable growth conditions. Building on the results in \cite{ouyang2024achieving}, Ouyang et al. \cite{ouyang2026sdeqmc} obtained the same $O(N^{-1+\varepsilon})$ RQMC rate for the estimator $ Q_N(F^{(m)}\circ \Phi^{-1})$ with any fixed number of time steps.  Under the smoothness and polynomial-growth assumptions stated in
\cite{ouyang2026sdeqmc}, for every fixed $m$ and every $\varepsilon>0$, $ (
      \mathbb E[|
        Q_{N}(F^{(m)}\circ \Phi^{-1})-\E[f(\widetilde X_{t_m})]
      |^2]
    )^{1/2}
    \le C_{\varepsilon,m}N^{-1+\varepsilon},$
where  $C_{\varepsilon,m}$ is a constant depending on
the number $m$ of time steps, equivalently on the nominal integration
dimension. 

For a uniform grid, under the standard regularity assumptions for first-order weak convergence of the EM scheme \cite{kloeden1992numerical}, $ |\E[f(\widetilde X_{t_m})]-\E[f(X_T)]|\le C m^{-1}.$
Therefore, reducing this discretization error requires increasing $m$. This increases the nominal dimension $dm$, while the constant $C_{\varepsilon,m}$ may also grow with $m$, which may lead to a deterioration in the QMC performance. Nevertheless, QMC performance often remains stable as $ m$ increases (see \cite{ouyang2026sdeqmc} and the numerical experiments below).  Classical QMC error bounds can be overly pessimistic for high-dimensional problems, as numerical results often show that QMC remains effective even when the nominal dimension is large. To explain this behavior, the QMC literature developed the concept of  effective dimension, which describes how the variance of an integrand is distributed across its input variables and their interactions \cite{caflisch1997Valuation}.  For the
Gaussian ANOVA decomposition of $F^{(m)}$, let
$\sigma_m^2=\var{F^{(m)}(\bm Z)}$ and let $V_k^{(m)}$ denote the sum of
the variances of all ANOVA components indexed by subsets of size $k$.  Then
$p_k^{(m)}:=V_k^{(m)}/\sigma_m^2$ is the normalized variance mass assigned to
interactions of order $k$.  At tolerance $\varepsilon\in(0,1)$, the
superposition effective dimension is the smallest $s$ for which
$\sum_{k=1}^s p_k^{(m)}\ge1-\varepsilon$, and the ANOVA mean dimension is
$\sum_{k=1}^m k p_k^{(m)}$ \cite{
liu2006MeanDimension,owen2003Dimension}.  The latter also equals a sum of
total-effect indices and can be estimated directly
\cite{hoyt2021EfficientEstimation}.  Thus these quantities measure how the
variance of $F^{(m)}$ is distributed over interaction orders, even though
$F^{(m)}$ formally depends on all $m$ Gaussian increments.  If almost all of
the variance is carried by components involving at most $s\ll m$ variables at
a time, then the superposition effective dimension is small, implying the
function is dominated by low-order interactions.  This variance
concentration, rather than the nominal value $m$ alone, is a reasonable
explanation for why QMC can remain accurate in some high-dimensional
applications \cite{caflisch1997Valuation,dickinson2006,owen2003Dimension}.

Some studies investigated the asymptotic behavior of effective dimension as the nominal dimension tends to infinity.
For a particular family of high-dimensional
test functions, Shukhman and Sobol' \cite{shukhman2015} proved that the average dimension, which is
the mean dimension used here, converges as the nominal dimension tends to infinity.  For spherical Gaussian inputs, Hoyt and Owen
\cite{hoyt2020MeanDimension} show that Lipschitz ridge functions have bounded
mean dimension, whereas, in the absence of sparsity, the mean dimension of discontinuous ridge functions can grow at the square-root rate in the number of variables. Under suitable moment conditions,
generalized multiquadric radial basis functions become asymptotically additive,
while Gaussian radial basis functions can exhibit a substantially wider range
of mean dimensions \cite{owen2023}. These results demonstrate that a large
nominal dimension alone does not determine the complexity of QMC integration.
Related work on Gaussian integrals uses active subspaces to select a direction
for preintegration and shows that preintegration cannot increase scrambled-net
variance while potentially improving integrand regularity
\cite{liu2023Preintegration}.  

The effective dimension viewpoint plays an important role in
computational finance. Brownian bridge constructions, principal component
analysis, and related path-generation techniques may concentrate a large
fraction of the variance into a small number of coordinates and reduce effective dimension, and thereby
improve the performance of QMC
\cite{caflisch1997Valuation,he2014Good,wang2006Effects,
wang2009Dimension,wang2003effectivea,wang2010QuasiMonte}. Related transformations
have also been developed for discontinuous payoff functions
\cite{wang2016Handling,wang2013}.

The studies reviewed above mainly concern specially structured integrands, models with explicit solution representations, or dimension reduction for a fixed number of discretization time steps. For a general SDE approximated by the EM scheme, a natural question is whether the effective dimension of the function \eqref{eq:intro-em-payoff} remains bounded as the time grid is refined. To the best of our knowledge, the asymptotic behavior of the effective dimension of the function \eqref{eq:intro-em-payoff} has not been characterized theoretically.

To simplify the notation and make the main message transparent, we present the rigorous analysis for the scalar case $d=1$ on the uniform grid $t_i=i\Delta t$ with $\Delta t=T/m$. The corresponding formulations for a multidimensional state and a general time grid are straightforward but notationally more involved.

In this paper, we connect the Gaussian ANOVA decomposition of
$F^{(m)}$ with the Wiener--It\^o chaos expansion of $f(X_T)$.  Let
$V_k^{(\infty)}$ denote the variance of the $k$-th Wiener chaos of $ f(X_T)$.
Under Assumption~\ref{ass:main-results}, which allows $f$ and its classical derivatives through order $K+1$ to have polynomial growth, we prove that, for every $1\le k\le K$,
\begin{equation}\label{eq:intro-super-dimension-limit}
    \lim_{m\to\infty}V_k^{(m)}=V_k^{(\infty)},
    \ \  \textrm{and} \ \ 
    \left|V_k^{(m)}-V_k^{(\infty)}\right|
    =O\bigl(m^{-1/2}\bigr).
\end{equation}
These relations give an eventual bound on the superposition effective dimension whenever
$K$ reaches the required limiting chaos quantile. 

Under Assumption~\ref{ass:main-results} with $K=1$ and $\var{f(X_T)}>0$, we prove separately that the ANOVA mean dimension $d_{\rm mean}^{(m)}$ of $F^{(m)}$ satisfies
\begin{equation}
\label{eq:intro-mean-dimension-limit}
    \lim_{m\to\infty}d_{\rm mean}^{(m)}
    =d_{\rm mean}^{(\infty)}
    :=\frac{\E[\|Df(X_T)\|_{L^2(0,T)}^2]}{\var{f(X_T)}},
\end{equation}
with the convergence order 
$O(m^{-1/2})$.
Here $Df(X_T)$ is the first Malliavin derivative of $f(X_T)$. Together, these results show that, although the nominal dimension increases under grid refinement ($ m$ tends to infinity), both the superposition effective dimension and the mean dimension remain bounded under the stated conditions. The numerical results in Section \ref{sec:numerical-examples} support this interpretation: the mean dimension remains stable as the grid is refined, while RQMC achieves lower observed errors than MC and shows no visible deterioration over the tested grid sizes. This helps to explain why QMC can perform well in SDE simulation even when the nominal dimension is large.

We also prove these convergence results under
weaker assumptions. Convergence of $f(\widetilde X_{t_m})$ to $f(X_T)$ in $L^2$ gives the
fixed-order variance limits in \eqref{eq:intro-super-dimension-limit} and an eventual superposition bound, while
convergence in the first-order Malliavin--Sobolev space
$\mathbb D^{1,2}$, defined in Section~\ref{sec: pre}, gives the mean dimension limit in
\eqref{eq:intro-mean-dimension-limit}. The tradeoff of the weaker assumption is that there is no universal convergence rate. Corollary~\ref{cor:lipschitz-payoff}
verifies them under explicit Lipschitz and first-derivative conditions, and
Example~\ref{ex:black-scholes-call} applies the result to the call option in Black--Scholes model.

The contributions of this paper can be summarized as follows.
\begin{itemize}
    \item We identify each Gaussian ANOVA component of $F^{(m)}$ with the Hermite terms having the same coordinate support; see Lemma~\ref{lem:anova_hermite}.

    \item For every $1\le k\le K$, we prove that the order-$k$ ANOVA variance converges to the variance of the $k$-th Wiener chaos, together with a quantitative convergence rate. This yields an eventual upper bound on the superposition effective dimension in terms of the limiting chaos-variance quantile; see Theorem~\ref{thm:var_convergence} and Theorem~\ref{thm:asymptotic-chaos-quantiles}.

    \item We prove the mean dimension limit \eqref{eq:intro-mean-dimension-limit} and its convergence rate. The underlying Malliavin estimates and the resulting bounds are given in  Theorem~\ref{thm:mean-dimension-limit}.
    \item We extend the results to substantially weaker regularity (see Theorem \ref{thm:qualitative-effective-dimension}). If $f(\widetilde X_{t_m}) $ converges to $ f(X_T)$ in $L^2$, then each fixed-order ANOVA variance converges to the corresponding Wiener--It\^o chaos variance; if the convergence holds in $\mathbb{D}^{1,2}$, then the ANOVA mean dimension convergence holds as \eqref{eq:intro-mean-dimension-limit}. The tradeoff is that no universal convergence rate is available. 
\end{itemize}

This paper is organized as follows.  Section \ref{sec: pre} reviews the Gaussian,
Wiener-chaos, and Malliavin tools used in the proofs.  Section \ref{sec: ANOVA decomp} establishes
the ANOVA--Hermite correspondence.  Section \ref{sec: main} establishes
the quantitative high-regularity results and the lower-regularity
results. Section \ref{sec:numerical-examples} presents the
numerical results. Detailed calculations for the nonlinear numerical example
and the proofs of several lemmas and propositions are provided in the
appendices.

\section{Preliminaries}\label{sec: pre}

We recall the Gaussian and Malliavin tools used below; standard references are
Nualart \cite{nualart2006Malliavin} and the references therein.  Let
$(\mathcal T,\mathcal B,\mu)$ be a $\sigma$-finite measure space.  The real
Hilbert space $ \mathcal H:=L^2(\mathcal T,\mathcal B,\mu)$
consists of equivalence classes of measurable real functions whose squared
absolute values are $\mu$-integrable, with inner product
$\langle h,g\rangle_{\mathcal H}=\int_{\mathcal T}hg\,\dd\mu$.  On a complete
probability space $(\Omega,\mathcal F,\mathbb P)$, an \emph{isonormal Gaussian
process} over $\mathcal H$ is a centered Gaussian family
$W=\{W(h):h\in\mathcal H\}$ satisfying $ \E[W(h)W(g)]=\langle h,g\rangle_{\mathcal H},
    \  h,g\in\mathcal H.$

For the white-noise setting induced by a standard one-dimensional Brownian motion $(W_t)_{t\in[0,T]}$, take $\mathcal T=[0,T]$, let $\mu$ be the Lebesgue measure, and define $  W(h)=\int_0^T h(t)\,\dd W_t.$
For a standard $d$-dimensional Brownian motion $(W^1,\ldots,W^d)$, one may instead take $\mathcal T=[0,T]\times\{1,\ldots,d\}$ and let $\mu$ be the product of the Lebesgue and counting measures. Then $ W(h)=\sum_{\ell=1}^d\int_0^T h(t,\ell)\,\dd W_t^\ell$, where $ \{W^{\ell}_t\}_{\ell = 1}^d$ are independent standard Brownian motions.

For $n\in\mathbb N_0:=\{0,1,\dots\}$, define the normalized Hermite polynomial \cite{nualart2006Malliavin}
by $ H_n(x)=\frac{(-1)^n}{n!}e^{x^2/2}
    \frac{\dd^n}{\dd x^n}e^{-x^2/2}.$
Its leading term is $x^n/n!$, and $ H_n'(x)=H_{n-1}(x),
    \ 
    (n+1)H_{n+1}(x)=xH_n(x)-H_{n-1}(x).$
The generating function is
\begin{equation}\label{eq: generative function}
    \exp\left(tx-\frac{t^2}{2}\right)
    =\sum_{n=0}^{\infty}H_n(x)t^n.
\end{equation}
If $(X,Y)$ is centered Gaussian with unit marginal variances and correlation
$\rho=\E[XY]$, multiplying the two generating functions and taking expectation
gives
\begin{equation}\label{eq: two}
    \E\left[
      \exp\left(tX-\frac{t^2}{2}\right)
      \exp\left(sY-\frac{s^2}{2}\right)
    \right]
    =\exp(\rho ts)
    =\sum_{n=0}^{\infty}\frac{\rho^n}{n!}t^ns^n.
\end{equation}
Substituting \eqref{eq: generative function} into \eqref{eq: two} and comparing the coefficients of $t^n s^m$ yields
\begin{equation}
    \E[H_n(X)H_m(Y)] = \frac{\rho^n}{n!}\delta_{m,n}
    = \frac{1}{n!}(\E[XY])^n\delta_{m,n},
\end{equation}
where $\delta_{n,m}$ is the Kronecker delta.

Let $\mathcal{G}:=\sigma\left(\{W(h):h\in\mathcal{H}\}\right)$ be the
$\sigma$-algebra generated by $W$.  The following is the
orthogonal Wiener--It\^o chaos decomposition of Gaussian $L^2$ (see, e.g., \cite[Theorem 1.1.1]{nualart2006Malliavin}).
\begin{lemma}\label{lem:orth-decomp-L2}
    The space $ L^2(\Omega,\mathcal G,\mathbb P)$ can be decomposed as 
    \begin{equation}
        L^2(\Omega,\mathcal G,\mathbb P)
        =\bigoplus_{n=0}^{\infty}\mathcal H_n,
    \end{equation}
    where $\mathcal H_n$ is the closed linear span of
    $\{H_n(W(h)):h\in\mathcal H,\ \|h\|_{\mathcal H}=1\}$, and
    $\bigoplus$ denotes the Hilbert-space orthogonal sum.
\end{lemma}

Let $\{e_i\}_{i\ge1}$ be an orthonormal basis of $\mathcal H$ and let
\[
    \mathcal J:=\left\{\alpha=(\alpha_1,\alpha_2,\ldots):
      \alpha_i\in\mathbb N_0,\quad
      |\alpha|:=\sum_{i=1}^{\infty}\alpha_i<\infty\right\}.
\]
For $\alpha\in\mathcal{J}$, set $\alpha!:=\prod_{i=1}^{\infty}\alpha_i!$ and for $ x := (x_1,x_2,\ldots)$, define $ H_\alpha(x):=\prod_{i=1}^{\infty}H_{\alpha_i}(x_i),$
where only finitely many factors differ from one. Correspondingly, we write
\begin{equation}\label{eq: basis element}
    \Phi_\alpha := \sqrt{\alpha!}\prod_{i=1}^{\infty}H_{\alpha_i}(W(e_i)),\qquad \alpha\in\mathcal{J}.
\end{equation} 
Then $\{\Phi_\alpha:\alpha\in\mathcal{J}, |\alpha|=n\}$ is a complete orthonormal system in $\mathcal{H}_n$. Consequently, $\{\Phi_\alpha:\alpha\in\mathcal{J}\}$ is a complete orthonormal system in $L^2(\Omega,\mathcal{G},\p)$.

For $m\ge1$, write $L^2(\mathcal T^m):=L^2(\mathcal T^m,\mu^{\otimes m})$. For $f\in L^2(\mathcal T^m)$, let $I_m(f)$ denote the $m$-th multiple Wiener--It\^o integral with respect to $W$; see, e.g., \cite{nualart2006Malliavin}. If $\mathfrak{S}_m$ is the permutation group of $\{1,\ldots,m\}$, define the symmetrization of $f$ by
\begin{equation}
    \widetilde f(t_1,\ldots,t_m)
    := \frac{1}{m!}\sum_{\sigma\in\mathfrak{S}_m}
    f(t_{\sigma(1)},\ldots,t_{\sigma(m)}),
\end{equation}
where $ \sigma = (\sigma(1),\dots,\sigma(m))$ is a permutation of $\{1,\ldots,m\}$. Denote by $L^2_s(\mathcal{T}^m)$ the subspace of symmetric square-integrable functions. The multiple integral $ I_m(f)$ depends only on the symmetric part of the kernel
\begin{equation}
    I_m(f)=I_m(\widetilde f).
\end{equation}
Moreover, for $f\in L^2(\mathcal{T}^m)$ and $g\in L^2(\mathcal{T}^n)$,
\begin{equation}
    \E\left[I_m(f)I_n(g)\right]
    = \delta_{m,n}\,m!\left<\widetilde f,\widetilde g\right>_{L^2(\mathcal{T}^m)}.
\end{equation}
The following lemma establishes the connection between the multiple Wiener--It\^o integral and the Hermite polynomials (see, e.g., \cite[Proposition 1.1.4]{nualart2006Malliavin}).
\begin{lemma}\label{lem:hermite_multiple_integral}
    Let $h\in\mathcal{H}$ satisfy $\|h\|_{\mathcal{H}}=1$. Then, for every $m\ge 1$,
    \begin{equation}
        I_m(h^{\otimes m}) = m! H_m(W(h)).
    \end{equation}
    Consequently,  $I_m$ maps the symmetric space $L^2_s(\mathcal{T}^m)$ isometrically, up to the factor $\sqrt{m!}$, onto the $m$-th Wiener chaos $\mathcal{H}_m$.
\end{lemma}

Combining Lemmas~\ref{lem:orth-decomp-L2} and
\ref{lem:hermite_multiple_integral} gives the usual Wiener--It\^o chaos
expansion.
\begin{theorem}\label{thm:decomp-F}
    For every $F\in L^2(\Omega,\mathcal G,\mathbb P)$, there is a unique
    sequence $f_n\in L^2_s(\mathcal T^n)$ such that
    \begin{equation}
        F=\sum_{n=0}^{\infty}I_n(f_n)
        \quad\text{in }L^2(\Omega),
    \end{equation}
    where $I_0(f_0)=f_0=\E[F]$.
\end{theorem}

We next recall the Malliavin derivative.  For an integer $q\ge1$, a smooth
cylindrical random variable has the form
\[
    F=g(W(h_1),\ldots,W(h_q)),
    \qquad h_i\in\mathcal H,
\]
where $g\in C_p^\infty(\mathbb R^q)$, meaning that $g$ and all its derivatives
have polynomial growth.  Its first Malliavin derivative is the random element
of $\mathcal H$ defined by
\[
    DF:=\sum_{i=1}^q
    \partial_i g(W(h_1),\ldots,W(h_q))h_i.
\]
For
$k\ge1$ and $p\ge1$, the Malliavin--Sobolev space $\mathbb D^{k,p}$ is the
closure of the space of these smooth cylindrical variables with
\begin{equation}
    \|F\|_{k,p}
    :=\left(\E[|F|^p]
      +\sum_{j=1}^k\E[\|D^jF\|_{L^2(\mathcal T^j)}^p]\right)^{1/p},
\end{equation}
where $D^jF$ denotes the $j$-th Malliavin derivative \cite{nualart2006Malliavin}.

Since $F^{(m)}$ is also viewed as a deterministic function of the Gaussian
vector $\bm Z\in\mathbb R^m$, we use the corresponding finite-dimensional
Gaussian Sobolev space. For integers $m\ge1$ and $r\ge0$,
let $W^{r,2}(\mathbb R^m,\varphi^{\otimes m})$ denote the space of functions in
$L^2(\mathbb R^m,\varphi^{\otimes m})$ whose weak partial derivatives of total
order at most $r$ also belong to this space. This is the finite-dimensional
counterpart of Malliavin--Sobolev regularity and will be used to differentiate
the Hermite expansion with respect to the Gaussian coordinates.

The following identity is the Stroock--Taylor formula; see \cite[Exercise 1.2.5]{nualart2006Malliavin}.

\begin{lemma}\label{lem:derivative-of-integral}
If $F\in\mathbb{D}^{k,2}$, and $ F = \sum_{n = 0}^{\infty} I_n(f_n)$, then 
\begin{equation}
    D_{t_1,\dots,t_k}^k F = \sum_{n = k}^{\infty} n(n-1)\cdots(n-k+1) I_{n-k}(f_n(\cdot,t_1,\dots,t_k)),
\end{equation}
where 
$D_{t_1,\ldots,t_k}^kF$ denotes the value of $D^kF$ at
$(t_1,\ldots,t_k)\in\mathcal T^k$, defined $\mu^{\otimes k}$-almost everywhere.
Consequently,
\begin{equation}
    \E\left[ \|D^k F\|^2_{L^2(\mathcal{T}^k)}\right] = \sum_{n = k}^{\infty} \frac{(n!)^2}{(n-k)!} \norm{f_n}_{L^2(\mathcal{T}^n)}^2.
\end{equation}
\end{lemma}

\section{ANOVA Decomposition and Hermite Expansion}\label{sec: ANOVA decomp}

To simplify the notation, we set $d=1$ and assume that $ \mathscr{G}$ is a uniform grid, i.e., $ \Delta t_{k+1} = \Delta t := T/m $ for all $ k $.  Thus the number of Gaussian coordinates is
the number of time steps. A multidimensional extension requires replacing the
grid index $i$ by $(i,\ell)$, using
$Z_{i,\ell}:=\Delta W_{t_i}^{\ell}/\sqrt{\Delta t_i}$. 
The $ i$-th standardized
increments is $Z_i=\Delta W_{t_i}/\sqrt{\Delta t}$, and the
function $F^{(m)}$ was defined in \eqref{eq:intro-em-payoff}.  Put $ e_i^{(m)}:=\1_{(t_{i-1},t_i]},
    \  i=1,\ldots,m.$
Then $\|e_i^{(m)}\|_{L^2(0,T)}=\sqrt{\Delta t}$,
$W(e_i^{(m)})=\Delta W_{t_i}$, and $ F^{(m)}(\bm Z)=f(\widetilde X_{t_m}).$
Applying the Malliavin chain rule to the finite collection of increments gives
\begin{equation}\notag
    \begin{aligned}
    D f(\widetilde{X}_{t_m}) &= DF^{(m)}\left(\frac{W(e_1^{(m)})}{\sqrt{\Delta t}},\ldots,\frac{W(e_m^{(m)})}{\sqrt{\Delta t}}\right)= \sum_{i=1}^m \frac{1}{\sqrt{\Delta t}}\partial_{z_i}F^{(m)}(\bm Z) e_i^{(m)}.
     \end{aligned}
\end{equation}
Thus
\begin{equation}\label{eq:partial-malliavin-relation}
    D_tf(\widetilde X_{t_m})
    =\frac1{\sqrt{\Delta t}}\,\partial_{z_i}F^{(m)}(\bm Z),
    \qquad t\in(t_{i-1},t_i].
\end{equation}
Here $D_tf(\widetilde X_{t_m})$ is the value  of the first
Malliavin derivative at time $t$ defined in Section \ref{sec: pre}.  Thus a Gaussian-coordinate
derivative is a scaled grid-cell value of the Malliavin derivative.

Following the framework in \cite{kuo2010Decompositions}, we introduce the ANOVA decomposition under the Gaussian measure. Let $\varphi$ denote the standard Gaussian density on $\R$. For $j\in 1{:}m:=\{1,\ldots,m\}$, define the integration operator $P_j:L^1(\R^m,\varphi^{\otimes m})\to L^1(\R^m,\varphi^{\otimes m})$ by
$ P_j(\psi)(\bm z)
    := \int_{\R}\psi(z_1,\ldots,z_{j-1},x_j,z_{j+1},\ldots,z_m)\varphi(x_j)\dd x_j .$
Then $P_j(\psi)(\bm z)$ is independent of $z_j$, $P_j^2=P_j$, and the operators commute by Fubini's theorem. For $u\subseteq 1{:}m$, set $ P_u:=\prod_{j\in u}P_j,\  P_\emptyset:=I,$
where the product may be taken in any order. Define the ANOVA components of $F^{(m)}$ by
\[
    F_u^{(m)}
    :=
    \left(\prod_{j\in u}(I-P_j)\right)P_{1{:}m\setminus u}F^{(m)},
    \qquad u\subseteq 1{:}m.
\]
Equivalently, we may write, for example,
\begin{equation}\label{eq:first-order-anova-conditional}
    F_{\{i\}}^{(m)}(Z_i)
    =
    \E[F^{(m)}(\bm Z)\mid Z_i]-\E[F^{(m)}(\bm Z)].
\end{equation}
The ANOVA decomposition of $ F^{(m)}$ is
\begin{equation}\label{eq:gaussian-anova}
    F^{(m)}(\bm Z)=\sum_{u\subseteq 1{:}m}F_u^{(m)}(\bm Z_u).
\end{equation}
If $j\in u$, then $ P_j(F_u^{(m)})
    =
    (P_j-P_j^2)\left(\prod_{\substack{j'\in u, j'\ne j}}(I-P_{j'})\right)
    P_{1{:}m\setminus u}F^{(m)}
    =0.$
Thus every active variable of $F_u^{(m)}$ has zero Gaussian mean.

The function $F^{(m)}$ has the Hermite expansion
\begin{equation}\label{eq:finite-hermite-expansion}
    F^{(m)}(\bm Z)
    = \sum_{\alpha\in\mathbb{N}_0^m} c_\alpha^{(m)}H_\alpha(\bm Z),
    \qquad
    H_\alpha(\bm Z):=\prod_{i=1}^m H_{\alpha_i}(Z_i),
\end{equation}
in $L^2(\mathbb R^m,\varphi^{\otimes m})$.  Here
$\alpha!:=\prod_{i=1}^m\alpha_i!$, and the coefficients are
\begin{equation}\label{eq:finite-hermite-coefficients}
    c_\alpha^{(m)}
    =\alpha!\,\E[F^{(m)}(\bm Z)H_\alpha(\bm Z)].
\end{equation}
This finite-dimensional Hermite expansion is the restriction of the Wiener--It\^o chaos expansion to the Gaussian subspace generated by the EM increments. Indeed, the functions $e_i^{(m)}$ are mutually orthogonal in $L^2(0,T)$ and $  Z_i=W(e_i^{(m)})/\|e_i^{(m)}\|_{L^2(0,T)} .$
For each $m$, extend $ \left\{e_i^{(m)}/\|e_i^{(m)}\|_{L^2(0,T)}\right\}_{i=1}^m$
to an orthonormal basis of $L^2(0,T)$ and choose this extension as the
basis $\{e_i\}_{i\ge1}$ used in the definition of $\Phi_\alpha$.  Then the random variables $ \sqrt{\alpha!}\,H_\alpha(\bm Z)
    =
    \sqrt{\alpha!}\prod_{i=1}^m
    H_{\alpha_i}\left(\frac{W(e_i^{(m)})}{\|e_i^{(m)}\|_{L^2(0,T)}}\right)$
are precisely the basis elements $\Phi_\alpha$ introduced in \eqref{eq: basis element}, restricted to multi-indices supported on the EM grid directions. Hence the Hermite expansion in \eqref{eq:finite-hermite-expansion} is consistent with the Malliavin/Wiener-chaos representation of $f(\widetilde X_{t_m})$.

For a multi-index $\alpha$, define its support by $ \operatorname{supp}(\alpha):=\{i\in 1{:}m:\alpha_i>0\}.$
The following lemma establishes the exact isomorphism between the ANOVA decomposition and the Hermite expansion, which is the key to our analysis of the effective dimension.
\begin{lemma} \label{lem:anova_hermite}
    For every subset $u\subseteq 1{:}m$, the Gaussian ANOVA component is the part of the Hermite expansion whose multi-indices have support exactly $u$:
    \begin{equation}
        F_u^{(m)}(\bm Z_u)
        = \sum_{\operatorname{supp}(\alpha)=u} c_\alpha^{(m)} H_\alpha(\bm Z).
    \end{equation}
\end{lemma}
\begin{proof}
    For fixed $ m$, let $ \widehat F_u(\bm Z_u)
        := \sum_{\operatorname{supp}(\alpha)=u} c_\alpha^{(m)} H_\alpha(\bm Z).$
    Every multi-index has a unique support, and therefore the family
    $\{\widehat F_u:u\subseteq 1{:}m\}$ sums to $F^{(m)}$. Since
    $\alpha_j=0$ for $j\notin u$, $\widehat F_u$ depends only on
    $\bm Z_u$. Moreover, for any $j\in u$,
    \begin{equation}
        \E[\widehat F_u \mid \bm Z_{u \setminus \{j\}}]
        = \sum_{\operatorname{supp}(\alpha)=u} c_\alpha^{(m)}
        \left( \prod_{i \in u \setminus \{j\}} H_{\alpha_i}(Z_i) \right)
        \E[H_{\alpha_j}(Z_j)].
    \end{equation}
    Since $\alpha_j\ge 1$ whenever $\operatorname{supp}(\alpha)=u$ and
    $j\in u$, the last expectation is zero. Thus each active variable of
    $\widehat F_u$ has zero Gaussian mean. The family
    $\{\widehat F_u:u\subseteq1{:}m\}$ therefore satisfies the defining
    properties of the Gaussian ANOVA decomposition, and uniqueness gives
    $F_u^{(m)}=\widehat F_u$.
\end{proof}

Consequently, the orthogonality of the Hermite polynomials gives the variance of
the ANOVA component $F_u^{(m)}$ for $\emptyset\ne u\subseteq1{:}m$,
\begin{equation} \label{eq:var_sigma}
    \sigma_{u,m}^2
    := \var{F_u^{(m)}(\bm Z_u)}
    = \sum_{\operatorname{supp}(\alpha)=u} \frac{(c_\alpha^{(m)})^2}{\alpha!}.
\end{equation}

\section{Main results}\label{sec: main}

We relate the ANOVA decomposition of $F^{(m)}$ to the
Wiener--It\^o chaos expansion of $f(X_T)$.    As defined in
\eqref{eq:intro-em-payoff}, $F^{(m)}$ is the deterministic Gaussian-coordinate
representation of $f(\widetilde X_{t_m})$ and satisfies
$F^{(m)}(\bm Z)=f(\widetilde X_{t_m})$.

\subsection{Fixed-order variance convergence}

For a subset $u\subseteq 1{:}m$, let $\1_u\in\mathbb{N}_0^m$ denote the
multi-index that is equal to one on $u$ and zero outside $u$. For
$J=(j_1,\ldots,j_r)\in(1{:}m)^r$, write $ \partial_J:=\partial_{z_{j_1}}\cdots\partial_{z_{j_r}}.$
The relation between Gaussian partial derivatives and the Malliavin derivative,
derived in \eqref{eq:partial-malliavin-relation}, gives, by induction over $r$,
\begin{equation}\label{eq:discrete-malliavin-scaling}
    \partial_J F^{(m)}(\bm Z)
    =
    (\Delta t)^{r/2}
    D_{t_{j_1},\ldots,t_{j_r}}^{r}f(\widetilde X_{t_m}) ,
\end{equation}
Because $f(\widetilde X_{t_m})$ depends on the Brownian path only through
the grid increments, its $r$th Malliavin derivative is constant on each
product of grid cells. Hence, if
$s_\ell\in(t_{j_\ell-1},t_{j_\ell}]$, then
\begin{equation}\label{eq:discrete-malliavin-constant}
    D_{s_1,\ldots,s_r}^{r}f(\widetilde X_{t_m})
    =
    D_{t_{j_1},\ldots,t_{j_r}}^{r}f(\widetilde X_{t_m}) .
\end{equation}

For an integer $q\ge0$, let $C_b^q([0,T]\times\mathbb R)$ denote the
space of functions whose mixed derivatives in $(t,x)$ of total order at most
$q$ are bounded and continuous.  The notation $C_b^q(\mathbb R)$ has the
analogous one-variable meaning.
For an integer $r\ge0$, let $C_p^r(\R)$ denote the space of
functions $f\in C^r(\R)$ such that $f$ and its classical derivatives
through order $r$ have polynomial growth.
\begin{assumption}
\label{ass:main-results}
Fix $K\ge 1$. The drift $b$ and diffusion $\sigma$ belong to
$C_b^{K+1}([0,T]\times\R)$, and $f\in C_p^{K+1}(\R)$.
\end{assumption}

The conclusions under Assumption~\ref{ass:main-results} remain valid
when $f$ is continuous and its weak derivatives through order $K+1$
satisfy the same polynomial growth bound almost everywhere.

The integer $K$ is a fixed regularity parameter, independent of $m$.
To prove that the order-$k$ ANOVA variance contribution of $f(\widetilde X_{t_m})$ converges to the variance of the $k$-th Wiener--It\^o chaos of $f(X_T)$, one must choose $K\ge k$.

\begin{proposition}
\label{prop:main-analytic-inputs}
Assume Assumption~\ref{ass:main-results} holds, then for each $m\ge1$, $ f(\widetilde X_{t_m})\in\mathbb D^{K+1,2},
    \ 
    f(X_T)\in\mathbb D^{K+1,2},$
and there is a constant $C$ independent of $m$ such that
\begin{equation}\label{eq:payoff-strong-rate}
    \E\left[
    |f(\widetilde X_{t_m})-f(X_T)|^2
    \right]\le C\Delta t .
\end{equation}
The first Malliavin derivatives satisfy the corresponding integrated strong
error estimate
\begin{equation}\label{eq:first-malliavin-strong-rate}
    \E\left[
    \|Df(\widetilde X_{t_m})-Df(X_T)\|_{L^2(0,T)}^2
    \right]
    \le C\Delta t .
\end{equation}
Moreover, for every $p\ge2$ and $1\le r\le K+1$, there is a constant
$M_{r,p}$, independent of $m$ and of the time grid $ \mathscr{G}$, such that
\begin{equation}\label{eq:uniform-malliavin-moments}
\begin{aligned}
    &\operatorname*{ess\,sup}_{(s_1,\ldots,s_r)\in[0,T]^r}
    \E\left[
    |D_{s_1,\ldots,s_r}^{r}f(X_T)|^p
    \right]
    \le M_{r,p}^p,\\
    &\sup_{1\le i_1,\ldots,i_r\le m}
    \E\left[
    \left|D_{t_{i_1},\ldots,t_{i_r}}^{r}
    f(\widetilde X_{t_m})\right|^p
    \right]
    \le M_{r,p}^p .
\end{aligned}
\end{equation}
\end{proposition}

\begin{proof}
See Appendix~\ref{app:verification-main-analytic-inputs}.
\end{proof}

Recall the Wiener--It\^o chaos expansion
\begin{equation}\label{eq:exact-chaos-main}
    f(X_T)=\E[f(X_T)]+\sum_{k=1}^{\infty}I_k(f_k),
    \qquad f_k\in L^2_s([0,T]^k).
\end{equation}
For every $k\ge1$, define the order-$k$ Wiener-chaos variance of
$f(X_T)$ by
\begin{equation}\label{eq:Vk-infinite}
    V_k^{(\infty)}
    :=\var{I_k(f_k)}
    =k!\norm{f_k}_{L^2([0,T]^k)}^2 .
\end{equation}
If $1\le k\le K+1$, the Stroock--Taylor formula in
Lemma~\ref{lem:derivative-of-integral} applies to $D^k f(X_T)$, and taking
expectations eliminates all chaos terms except the $k$-th one. Hence, for Lebesgue-almost every
$(s_1,\ldots,s_k)\in[0,T]^k$,
\[
    \E[D_{s_1,\ldots,s_k}^k f(X_T)]=k!f_k(s_1,\ldots,s_k).
\]
Consequently, for $1\le k\le K+1$,
\begin{equation}\label{eq:cont_var}
    V_k^{(\infty)}
    =\frac{1}{k!}
      \int_{[0,T]^k}
      \left(\E[D_{s_1,\ldots,s_k}^k f(X_T)]\right)^2
      \dd s_1\cdots\dd s_k .
\end{equation}

For $f(\widetilde X_{t_m})$, the Gaussian ANOVA decomposition is
\begin{equation}\label{eq:anova-main-results}
    f(\widetilde X_{t_m})
    =
    \sum_{u\subseteq 1{:}m}F_u^{(m)}(\bm Z_u)
    =
    \sum_{k=0}^m\sum_{|u|=k}F_u^{(m)}(\bm Z_u).
\end{equation}
For $1\le k\le m$, we define the order-$k$ ANOVA variance of $f(\widetilde X_{t_m})$ by
\begin{equation}\label{eq:Vk-finite}
    V_k^{(m)}
    :=
    \sum_{|u|=k}\var{F_u^{(m)}(\bm Z_u)}
    =
    \sum_{|u|=k}
    \sum_{\operatorname{supp}(\alpha)=u}
    \frac{(c_\alpha^{(m)})^2}{\alpha!},
\end{equation}
where the second equality follows from Lemma~\ref{lem:anova_hermite}.

\begin{lemma}
\label{lem:coeff_deriv}
Let $\alpha:=(\alpha_1,\dots,\alpha_m)\in\mathbb N_0^m$ and write
$\partial_{\bm z}^{\alpha}:=\prod_{i=1}^m
\partial_{z_i}^{\alpha_i}$. Assume that $F^{(m)}\in
W^{|\alpha|,2}(\R^m,\varphi^{\otimes m})$. Then, with the derivative understood
in the weak Gaussian Sobolev sense,
\begin{equation}\label{eq:coeff-deriv-correct}
    c_\alpha^{(m)}
    =
    \E[\partial_{\bm z}^{\alpha}F^{(m)}(\bm Z)] .
\end{equation}
\end{lemma}

The proof identifies the Hermite coefficient by Gaussian integration by
parts; see Appendix~\ref{sec:supp-proof-coeff-deriv}. This identity is used in Lemma~\ref{lem:fixed-degree-repetitions}
to control $L_k^{(m)}$ in
Theorem~\ref{thm:var_convergence}.

\begin{lemma}\label{lem:trace}
Let $u\subseteq1{:}m$ and $r\ge1$. Assume that $F_u^{(m)}$ belongs to the
Gaussian Sobolev space $W^{r,2}(\R^m,\varphi^{\otimes m})$, so that its Hermite
expansion may be differentiated $r$ times in $L^2$. Then
\begin{equation}\label{eq:trace-identity}
    \sum_{j_1,\ldots,j_r\in u}
    \E\left[(\partial_{j_1}\cdots\partial_{j_r}F_u^{(m)})^2\right]
    =
    \sum_{\operatorname{supp}(\alpha)=u}
    \frac{(c_\alpha^{(m)})^2}{\alpha!}\,(|\alpha|)_r,
\end{equation}
where $(n)_r:=n(n-1)\cdots(n-r+1)$ is the falling factorial, with
$(n)_r=0$ for $n<r$.
\end{lemma}

The proof differentiates the Hermite expansion and evaluates the
resulting multiplicity sum by the generalized Leibniz rule; see
Appendix~\ref{sec:supp-proof-trace}. 

\begin{lemma}
\label{lem:anova-derivative-bound}
Suppose $  F^{(m)}\in W^{r,2}(\R^m,\varphi^{\otimes m}).$
Let $u\subseteq 1{:}m$ and $J=(j_1,\ldots,j_r)\in u^r$. Then
$F_u^{(m)}\in W^{r,2}(\R^m,\varphi^{\otimes m})$ and
\begin{equation}\label{eq:anova-derivative-bound}
    \E[(\partial_JF_u^{(m)})^2]
    \le
    \E[(\partial_JF^{(m)})^2].
\end{equation}
\end{lemma}

The proof differentiates the ANOVA projection formula and uses the
contraction of the Gaussian orthogonal projections; see
Appendix~\ref{sec:supp-proof-anova-derivative-bound}. It transfers derivative bounds from $F^{(m)}$ to its ANOVA
components, enabling the tail estimate used in Theorem~\ref{thm:var_convergence}.

\begin{lemma}\label{lem:high-degree-tail}
Let $1\le k\le K$. Under Assumption~\ref{ass:main-results},
\begin{equation}\label{eq:high-degree-tail}
    R_k^{(m)}
    :=
    \sum_{|u|=k}
    \sum_{\substack{\operatorname{supp}(\alpha)=u\\|\alpha|\ge k+1}}
    \frac{(c_\alpha^{(m)})^2}{\alpha!}
    \le C_k\Delta t,
\end{equation}
where $C_k$ is independent of $m$.
\end{lemma}

The proof combines Lemmas~\ref{lem:trace}--\ref{lem:anova-derivative-bound}
with the discrete Malliavin scaling to obtain $R_k^{(m)}=O(\Delta t)$; see
Appendix~\ref{sec:supp-proof-high-degree-tail}.

\begin{lemma}
\label{lem:fixed-degree-repetitions}
Let $1\le k\le K$ and $m\ge k$. Under
Assumption~\ref{ass:main-results}, define
\begin{equation}\label{eq:fixed-degree-repetitions}
    L_k^{(m)}
    :=
    \sum_{\substack{\alpha\in\mathbb N_0^m\\
    |\alpha|=k,\ |\operatorname{supp}(\alpha)|\le k-1}}
    \frac{(c_\alpha^{(m)})^2}{\alpha!}.
\end{equation}
Then $L_1^{(m)}=0$, and for $k\ge2$,
\begin{equation}\label{eq:fixed-degree-repetition-bound}
    L_k^{(m)}
    \le
    M_{k,2}^2(\Delta t)^k
    \sum_{r=1}^{k-1}
    \binom mr\binom{k-1}{r-1}
    \le C_k^{\rm rep}\Delta t ,
\end{equation}
where $C_k^{\rm rep}$ is independent of $m$.
\end{lemma}

The proof combines Lemma~\ref{lem:coeff_deriv} with the discrete
Malliavin scaling; see Appendix~\ref{sec:supp-proof-fixed-degree-repetitions}. 

Combining Lemmas~\ref{lem:coeff_deriv}--\ref{lem:fixed-degree-repetitions} with the strong convergence of EM scheme \eqref{eq:payoff-strong-rate}, we obtain the following fixed-order variance convergence result.
\begin{theorem}
\label{thm:var_convergence}
Let $V_k^{(m)}$ and $V_k^{(\infty)}$ be the order-$k$ ANOVA
variance of $F^{(m)}$ and the order-$k$ Wiener-chaos variance of $f(X_T)$ defined in
\eqref{eq:Vk-finite} and \eqref{eq:Vk-infinite}, respectively.  If
$1\le k\le K$ and Assumption~\ref{ass:main-results} holds, then
there is a constant $C_k$, independent of $m$, such that, for $m\ge k$,
\begin{equation}\label{eq:variance-spectrum-convergence}
    \left|V_k^{(m)}-V_k^{(\infty)}\right|
    \le
    C_k m^{-1/2}.
\end{equation}
\end{theorem}

\begin{proof}
For $G=\E[G]+\sum_{q=1}^\infty I_q(g_q)$, set
$\mathsf J_kG:=I_k(g_k)$, $  C_k^{(m)}
    :=
    \|\mathsf J_k f(\widetilde X_{t_m})\|_{L^2(\Omega)}^2 .$
The Hermite polynomials of total degree $k$ form an orthogonal basis of the
$k$-th chaos generated by the EM increments. Therefore,
\begin{equation}\label{eq:finite-total-degree-chaos}
    C_k^{(m)}
    =
    \sum_{|\alpha|=k}\frac{(c_\alpha^{(m)})^2}{\alpha!}
    =
    A_k^{(m)}+L_k^{(m)},
    \qquad
    A_k^{(m)}
    :=
    \sum_{|u|=k}(c_{\1_u}^{(m)})^2 .
\end{equation}
For $f(X_T)$, $ \mathsf J_k f(X_T)=I_k(f_k),
    \ 
    \|\mathsf J_k f(X_T)\|_{L^2(\Omega)}^2=V_k^{(\infty)}.$
Since $\mathsf J_k$ is a contraction and
\eqref{eq:payoff-strong-rate} holds,
\[
\begin{aligned}
    |C_k^{(m)}-V_k^{(\infty)}|
    &\le
    \left(
    \|f(\widetilde X_{t_m})\|_{L^2(\Omega)}
    +\|f(X_T)\|_{L^2(\Omega)}
    \right)
    \|f(\widetilde X_{t_m})-f(X_T)\|_{L^2(\Omega)}\\
    &\le C(\Delta t)^{\frac{1}{2}}.
\end{aligned}
\]
On the other hand, splitting the support-$k$ Hermite coefficients by total
degree gives
\[
    V_k^{(m)}=A_k^{(m)}+R_k^{(m)}
    =C_k^{(m)}-L_k^{(m)}+R_k^{(m)}.
\]
Lemma~\ref{lem:fixed-degree-repetitions} bounds $L_k^{(m)}$ by
$C_k^{\rm rep}\Delta t$, while Lemma~\ref{lem:high-degree-tail} gives the same
order for $R_k^{(m)}$. Combining the three estimates proves
\eqref{eq:variance-spectrum-convergence}.
\end{proof}

\subsection{Superposition effective dimension}

Assume $\sigma_m^2:=\var{F^{(m)}(\bm Z)}>0$. For
$\varepsilon\in(0,1)$, define the superposition effective dimension of $ F^{(m)}$ at the level $ 1-\varepsilon$
\cite{caflisch1997Valuation,liu2006MeanDimension,owen2003Dimension} by
\begin{equation}\label{eq:superposition-effective-dimension}
    d_{\rm sup}^{(m)}(\varepsilon)
    :=
    \min\left\{
    s\in\{1,\ldots,m\}:
    \sum_{k=1}^sV_k^{(m)}
    \ge(1-\varepsilon)\sigma_m^2
    \right\}.
\end{equation}
For every fixed $s\le K$, Theorem~\ref{thm:var_convergence} gives $ \lim_{m\to\infty}\sum_{k=1}^sV_k^{(m)}
    =\sum_{k=1}^sV_k^{(\infty)}.$
The following result is therefore a direct consequence
of fixed-order variance convergence on the effective dimension.

\begin{theorem}
\label{thm:asymptotic-chaos-quantiles}
Suppose that
$\sigma_\infty^2:=\var{f(X_T)}>0$.
Let $0<\varepsilon'<\varepsilon<1$ and define  $s_{\varepsilon'}^{(\infty)}$ by
\begin{equation}\label{eq: superposition dim infty}
    s_{\varepsilon'}^{(\infty)}
    :=
    \min\left\{
    s\in\mathbb N:
    \sum_{k=1}^sV_k^{(\infty)}
    \ge(1-\varepsilon')\sigma_\infty^2
    \right\}.
\end{equation}
If Assumption~\ref{ass:main-results} holds with
$K\ge s_{\varepsilon'}^{(\infty)}$, then, for all sufficiently large $m$,
\[
    d_{\rm sup}^{(m)}(\varepsilon)
    \le s_{\varepsilon'}^{(\infty)} .
\]
\end{theorem}

\begin{proof}
Set $s=s_{\varepsilon'}^{(\infty)}$.  By
\eqref{eq:payoff-strong-rate}, the variances satisfy $ \lim_{m\to\infty}\sigma_m^2=\sigma_\infty^2.$
Thus $\sigma_m^2>0$ for all
sufficiently large $m$. Moreover, Theorem~\ref{thm:var_convergence} implies
\[
    \lim_{m\to\infty}\left(
    \sum_{k=1}^sV_k^{(m)}-(1-\varepsilon)\sigma_m^2
    \right)
    =
    \sum_{k=1}^sV_k^{(\infty)}
    -(1-\varepsilon)\sigma_\infty^2
    \ge
    (\varepsilon-\varepsilon')\sigma_\infty^2>0.
\]
Thus the defining inequality in
\eqref{eq:superposition-effective-dimension} holds eventually, which proves the
claim.
\end{proof}

The superposition effective dimension result relies on the stronger, order-by-order convergence result: for every fixed $1\le k\le K$, the order-$k$ ANOVA variance converges to the variance of the $k$-th Wiener--It\^o chaos. To obtain the superposition bound at order $s_{\varepsilon'}^{(\infty)}$, this convergence must hold for every $k\le s_{\varepsilon'}^{(\infty)}$, and hence $K\ge s_{\varepsilon'}^{(\infty)}$ is required. 

\subsection{Mean dimension}

Fixed-order variance convergence controls the partial sum $\sum_{k=1}^s V_k^{(m)}$ for each fixed $ s \le K$, but it does not by itself control the variance contributions
from all orders.  Since the mean dimension weights the order-$k$
contribution by $k$, its convergence requires a separate argument using the first-
and second-order Malliavin derivatives.

Assume that $ \sigma_m^2:=\var{F^{(m)}(\bm Z)}>0.$
Following \cite{liu2006MeanDimension,owen2003Dimension}, the ANOVA mean dimension $d_{\rm mean}^{(m)} $ of $F^{(m)}$ is the average number of variables involved in an ANOVA component, weighted by that component's share of the total variance.  The component variance
$\sigma_{u,m}^2$ is defined in \eqref{eq:var_sigma}, and the mean dimension is 
\begin{equation}\label{eq:mean-dimension-definition}
    d_{\rm mean}^{(m)}
    :=
    \frac{N_m}{\sigma_m^2},
    \qquad
    \textrm{where}\ N_m
    :=
    \sum_{\emptyset\ne u\subseteq1{:}m}
    |u|\,\sigma_{u,m}^2
    =
    \sum_{k=1}^m kV_k^{(m)} .
\end{equation}
The coordinatewise inverse Gaussian distribution function is
measure-preserving, so this definition agrees with the ANOVA mean dimension of
the corresponding integrand on the unit cube.

\begin{lemma}
\label{lem:mean-dimension-energy}
Suppose $F^{(m)}\in W^{2,2}(\R^m,\varphi^{\otimes m})$. For
$j\in1{:}m$, write
$\bm Z_{-j}:=\bm Z_{1{:}m\setminus\{j\}}$ and let $ \overline\tau_{j,m}^2
    :=
    \sum_{\substack{u\subseteq1{:}m\\j\in u}}\sigma_{u,m}^2$
be the total-effect variance of coordinate $j$, and define $ Q_m
    :=
    \sum_{j=1}^m
    \E[(\partial_jF^{(m)}(\bm Z))^2].$
Then
\begin{equation}\label{eq:mean-total-effect}
    N_m
    =
    \sum_{j=1}^m\overline\tau_{j,m}^2
    =
    \sum_{j=1}^m
    \E\left[
    \var{F^{(m)}(\bm Z)\mid\bm Z_{-j}}
    \right],
\end{equation}
and
\begin{equation}\label{eq:mean-energy-comparison}
    0
    \le
    Q_m-N_m
    \le
    \frac12
    \sum_{j=1}^m
    \E[(\partial_{jj}F^{(m)}(\bm Z))^2].
\end{equation}
\end{lemma}

\begin{proof}
The first equality in \eqref{eq:mean-total-effect} follows by counting each
ANOVA component once for every active coordinate. Conditioning the ANOVA
expansion on $\bm Z_{-j}$ removes precisely the components whose support
contains $j$. Orthogonality then gives the second equality. For \eqref{eq:mean-energy-comparison}, Lemma~\ref{lem:anova_hermite} and
\eqref{eq:var_sigma} give $ N_m
    =
    \sum_{\alpha\ne0}
    |\operatorname{supp}(\alpha)|
    \frac{(c_\alpha^{(m)})^2}{\alpha!}.$
Differentiating the Hermite expansion in Gaussian $L^2$ yields $ Q_m
    =
    \sum_{\alpha\ne0}
    |\alpha|
    \frac{(c_\alpha^{(m)})^2}{\alpha!}$
and
\[
    \sum_{j=1}^m
    \E[(\partial_{jj}F^{(m)})^2]
    =
    \sum_{\alpha}
    \left(\sum_{j=1}^m\alpha_j(\alpha_j-1)\right)
    \frac{(c_\alpha^{(m)})^2}{\alpha!}.
\]
For every integer $a\ge1$, $a-1\le a(a-1)/2$. Applying this inequality to
each positive $\alpha_j$ proves \eqref{eq:mean-energy-comparison}. 
\end{proof}

\begin{theorem}
\label{thm:mean-dimension-limit}
Suppose Assumption~\ref{ass:main-results} holds with $K\ge1$, and assume $ \sigma_\infty^2:=\var{f(X_T)}>0.$
Then $\sigma_m^2>0$ for all sufficiently large $m$, and there is a constant
$C$, independent of $m$, such that, for all sufficiently large $m$,
\begin{equation}\label{eq:mean-dimension-rate}
    \left|
    d_{\rm mean}^{(m)}-d_{\rm mean}^{(\infty)}
    \right|
    \le C(\Delta t)^{1/2},
\end{equation}
where
\begin{equation}\label{eq:mean-dimension-limit}
    d_{\rm mean}^{(\infty)}
    :=
    \frac{\E[\|Df(X_T)\|_{L^2(0,T)}^2]}{\sigma_\infty^2} =
    \frac{\sum_{n=1}^\infty nV_n^{(\infty)}}
    {\sum_{n=1}^\infty V_n^{(\infty)}} .
\end{equation}
Moreover, there exists $m_0\ge1$ such that for $ m \ge m_0$,
\begin{equation}\label{eq:uniform-mean-bound}
    d_{\rm mean}^{(m)}
    \le
    D_*:=
    \frac{2T M_{1,2}^2}{\sigma_\infty^2},
\end{equation}
where $M_{1,2}$ is the constant in
\eqref{eq:uniform-malliavin-moments} for $r=1$ and $p=2$.
\end{theorem}

\begin{proof}
The relations \eqref{eq:discrete-malliavin-scaling} and \eqref{eq:discrete-malliavin-constant}  give
\begin{equation}\label{eq:discrete-dirichlet-energy}
    Q_m
    =
    \Delta t\sum_{j=1}^m
    \E\left[
    |D_{t_j}f(\widetilde X_{t_m})|^2
    \right]
    =
    \E[\|Df(\widetilde X_{t_m})\|_{L^2(0,T)}^2].
\end{equation}
Likewise, Proposition~\ref{prop:main-analytic-inputs} gives
\[
\begin{aligned}
    \sum_{j=1}^m
    \E[(\partial_{jj}F^{(m)})^2]
    &=
    (\Delta t)^2\sum_{j=1}^m
    \E\left[
    |D_{t_j,t_j}^{2}f(\widetilde X_{t_m})|^2
    \right]\le TM_{2,2}^2\Delta t.
\end{aligned}
\]
Thus Lemma~\ref{lem:mean-dimension-energy} implies that
\begin{equation}\label{eq:mean-numerator-energy-gap}
    0\le Q_m-N_m\le\frac12TM_{2,2}^2\Delta t.
\end{equation}

Set $Q_\infty:=\E[\|Df(X_T)\|_{L^2(0,T)}^2]$. The identity
\eqref{eq:discrete-dirichlet-energy}, the Cauchy--Schwarz inequality, the
uniform first-derivative bound, and
\eqref{eq:first-malliavin-strong-rate} give
\[
\begin{aligned}
    |Q_m-Q_\infty|
    &\le
    \left(
    \E[\|Df(\widetilde X_{t_m})\|_{L^2(0,T)}^2]^{1/2}
    +\E[\|Df(X_T)\|_{L^2(0,T)}^2]^{1/2}
    \right)\\
    &\qquad\times
    \E\left[
    \|Df(\widetilde X_{t_m})-Df(X_T)\|_{L^2(0,T)}^2
    \right]^{1/2}
    \le C(\Delta t)^{1/2}.
\end{aligned}
\]
Together with \eqref{eq:mean-numerator-energy-gap}, this yields
$|N_m-Q_\infty|\le C(\Delta t)^{1/2}$. Similarly,
\eqref{eq:payoff-strong-rate} and the uniform $L^2$ bounds imply $ |\sigma_m^2-\sigma_\infty^2|
    \le C(\Delta t)^{1/2}.$
Since $\sigma_m^2\ge\sigma_\infty^2/2$ for all sufficiently large $m$,
\[
\begin{aligned}
    \left|
    \frac{N_m}{\sigma_m^2}-\frac{Q_\infty}{\sigma_\infty^2}
    \right|
    &\le
    \frac{|N_m-Q_\infty|}{\sigma_m^2}
    +\frac{Q_\infty|\sigma_m^2-\sigma_\infty^2|}
    {\sigma_m^2\sigma_\infty^2}
    \le C(\Delta t)^{1/2}.
\end{aligned}
\]
This proves \eqref{eq:mean-dimension-rate}. The second equality in
\eqref{eq:mean-dimension-limit} follows from
Lemma~\ref{lem:derivative-of-integral} with $k=1$, $ \E[\|Df(X_T)\|_{L^2(0,T)}^2]
    =
    \sum_{n=1}^\infty nV_n^{(\infty)}.$
Finally, \eqref{eq:discrete-dirichlet-energy} and
\eqref{eq:uniform-malliavin-moments} imply $N_m\le Q_m\le TM_{1,2}^2$.
For all sufficiently large $m$,
$\sigma_m^2\ge\sigma_\infty^2/2>0$, which gives
\eqref{eq:uniform-mean-bound}.
\end{proof}

In contrast to the order-by-order analysis used for the superposition effective dimension, the mean dimension is a single aggregate quantity involving the variance contributions from all orders. Its convergence is proved directly using first- and second-order Malliavin derivative estimates, without establishing convergence of each individual variance order. For the mean dimension rate, Assumption~\ref{ass:main-results} with $K=1$ suffices; the condition on $f$ is $f\in C_p^2(\R)$.

\subsection{Convergence at lower regularity}

The above results give an $O(m^{-1/2})$ convergence rate for $V_k^{(m)}$, $1\le k\le K$, and for the mean dimension, and an eventual upper bound on the superposition effective dimension and mean dimension. We now establish the corresponding limits and superposition bound under weaker assumptions, without a universal convergence rate.

\begin{theorem}
\label{thm:qualitative-effective-dimension}
Assume that $\var{f(X_T)}>0$.
    \begin{enumerate}[label=(\alph*)]
\item \label{en:super dim}If $f(X_T),f(\widetilde X_{t_m})\in L^2(\Omega)$, $m\ge1$, and $\lim_{m\to\infty}\|f(\widetilde X_{t_m})-f(X_T)\|_{L^2(\Omega)}=0$,
then, for every fixed $k\ge1$, $ \lim_{m\to\infty}V_k^{(m)}=V_k^{(\infty)}.$
Consequently, for $ 0<\varepsilon'<\varepsilon<1$,
$  d_{\rm sup}^{(m)}(\varepsilon)
    \le s_{\varepsilon'}^{(\infty)}$
for all sufficiently large $m$, where $ s_{\varepsilon'}^{(\infty)}$ is defined by \eqref{eq: superposition dim infty}.

\item \label{en:mean dim} If $f(X_T),f(\widetilde X_{t_m})\in\mathbb D^{1,2}$, $m\ge1$, and $\lim_{m\to\infty}\|f(\widetilde X_{t_m})-f(X_T)\|_{1,2}=0$, then
\[
    \lim_{m\to\infty}d_{\rm mean}^{(m)}
    =\frac{\E[\|Df(X_T)\|_{L^2(0,T)}^2]}{\var{f(X_T)}}.
\]
\end{enumerate}
\end{theorem}

\begin{proof}
See Appendix~\ref{sec:supp-qualitative-effective-dimension}.
\end{proof}

\begin{corollary}
\label{cor:lipschitz-payoff}
Suppose that, for some $L>0$,
\begin{equation}
|b(t,x)-b(s,y)|+|\sigma(t,x)-\sigma(s,y)|
\le L(|t-s|^{1/2}+|x-y|),
\label{eq:low-regularity-space-lipschitz}
\end{equation}
for all $s,t\in[0,T]$ and $x,y\in\R$. If $f:\R\to\R$ is globally
Lipschitz and $\var{f(X_T)}>0$, then the conditions of
part~\ref{en:super dim} of Theorem~\ref{thm:qualitative-effective-dimension}
hold.
If, in addition, $\partial_xb$ and $\partial_x\sigma$ are bounded and
continuous on $[0,T]\times\R$, and the first-order weak derivative of $ f$ has a bounded representative
that is continuous except at finitely many points, then the conditions of
part~\ref{en:mean dim} also hold.
\end{corollary}

\begin{proof}
See Appendix~\ref{sec:supp-lipschitz-payoff}.
\end{proof}

\begin{example}
\label{ex:black-scholes-call}
Let $X_0>0$, $K_0>0$, $\nu>0$, and consider the Black--Scholes model
\[
    \dd X_t=rX_t\,\dd t+\nu X_t\,\dd W_t,
    \qquad 0\le t\le T,
\]
with the European call payoff $f_{K_0}(x):=\max\{x-K_0,0\}$. Here
$b(t,x)=rx$ and $\sigma(t,x)=\nu x$ satisfy
\eqref{eq:low-regularity-space-lipschitz},
and their first spatial derivatives are constant. The payoff is globally
Lipschitz and has weak derivative
$(f_{K_0})_{\rm w}'=\1_{(K_0,\infty)}$. Corollary~\ref{cor:lipschitz-payoff}
therefore applies directly. In particular, the superposition effective
dimension is eventually bounded and $ \lim_{m\to\infty}d_{\rm mean}^{(m)}
    =\frac{T\nu^2\E[X_T^2\1_{\{X_T>K_0\}}]}
    {\var{(X_T-K_0)_+}}<\infty,$
where we used $D_sX_T=\nu X_T$ for $0\le s\le T$. Multiplication by the
discount factor $e^{-rT}$ does not change either effective dimension.
\end{example}

Theorem~\ref{thm:qualitative-effective-dimension} and
Corollary~\ref{cor:lipschitz-payoff} show that the effective dimensions of the
EM integrand for the Black--Scholes European call option remain bounded under
grid refinement. In Section~\ref{sec:numerical-examples}, we provide direct
numerical evidence that its RQMC performance remains stable as the number of
EM time steps increases.

\section{Numerical examples}
\label{sec:numerical-examples}

This section illustrates the theoretical results on effective dimension
and their implications for RQMC. Throughout this section, RQMC methods use scrambled Sobol' points.

\subsection{Closed-form Brownian benchmarks}

Set $d=1$, $T=1$, $x_0=0$, $b=0$, and $\sigma=1$ in SDE
\eqref{eq: sde}.
Then the SDE \eqref{eq: sde} has the explicit solution $X_1=W_1$, and the terminal EM state satisfies
$\widetilde X_{t_m}=X_1$ for every $m$.  Hence $F^{(m)}$ is
\begin{equation}\label{eq: example1}
    F^{(m)}(\bm Z)
    =
    f\left(m^{-1/2}\sum_{i=1}^m Z_i\right), \quad Z_i \sim N(0,1).
\end{equation}
This is an equal-weight Gaussian ridge function of the form studied by Hoyt
and Owen \cite{hoyt2020MeanDimension}. In particular, if $ \bm\theta_m
    :=
    m^{-1/2}(1,\ldots,1)^\top,$
then $\|\bm\theta_m\|_2=1$ and
$F^{(m)}(\bm Z)=f(\bm\theta_m^\top\bm Z)$.

All functions $f$ considered below belong to $C_b^\infty$ and therefore
satisfy Assumption~\ref{ass:main-results} for every fixed $K$.  To distinguish
different choices of $f$, write $d_{\rm mean}^{(m)}(f)$ for the ANOVA mean
dimension of the function
$F^{(m)}(\bm Z)$ defined in \eqref{eq: example1}, and write
$d_{\rm mean}^{(\infty)}(f)$ for its corresponding limit.  Let $ Y:=m^{-1/2}\sum_{i=1}^m Z_i,$
and, for a fixed $j\in1{:}m$, replace $Z_j$ by an independent copy $Z_j'$ to obtain  $ Y^{(j)}
    :=
    Y-m^{-1/2}Z_j+m^{-1/2}Z_j'.$
By exchangeability and 
\eqref{eq:mean-total-effect},
\begin{equation}
\label{eq:brownian-exact-mean-dimension}
    d_{\rm mean}^{(m)}(f)
    =
    \frac{
        m\left(
        \E[f(Y)^2]-\E[f(Y)f(Y^{(j)})]
        \right)
    }{
        \var{f(Y)}
    }.
\end{equation}
Since $(Y,Y^{(j)})$ is a standard bivariate Gaussian vector with correlation
$1-1/m$, the resulting mean dimensions can be evaluated directly.

For $f_1(x)=\sin(\omega x)$, $f_2(x)=\cos(\omega x)$ and $f_3(x)=e^{-\beta x^2}$ with
 $\omega>0$, $\beta>0$, their mean dimension are
{\small \begin{align}
    d_{\rm mean}^{(m)}(f_1)
    &=
    \frac{m(1-e^{-\omega^2/m})(1+e^{-2\omega^2+\omega^2/m})}{1-e^{-2\omega^2}},
    \notag\\
    d_{\rm mean}^{(m)}(f_2)
    &=
    \frac{m(1-e^{-\omega^2/m})(1-e^{-2\omega^2+\omega^2/m})}{(1-e^{-\omega^2})^2},
    \notag\\
    d_{\rm mean}^{(m)}(f_3)
    &=
    \frac{m\left[
    (1+4\beta)^{-1/2}
    -\{(1+2\beta/m)(1+4\beta-2\beta/m)\}^{-1/2}
    \right]}
    {(1+4\beta)^{-1/2}-(1+2\beta)^{-1}}.\notag
\end{align}
}
Taking $m\to\infty$ gives the following explicit limiting mean
dimensions
{\small
\begin{align*}
    \lim_{m\to\infty}d_{\rm mean}^{(m)}(f_1)
    &=d_{\rm mean}^{(\infty)}(f_1)=\omega^2\coth(\omega^2),\\
    \lim_{m\to\infty}d_{\rm mean}^{(m)}(f_2)
    &=d_{\rm mean}^{(\infty)}(f_2)=\omega^2\coth(\omega^2/2),\\
    \lim_{m\to\infty}d_{\rm mean}^{(m)}(f_3)
    &=d_{\rm mean}^{(\infty)}(f_3)
    =
    \frac{4\beta^2}{1+4\beta}
    \left(
    1-\frac{\sqrt{1+4\beta}}{1+2\beta}
    \right)^{-1}.
\end{align*}
}
These limits agree with the value $\E[\|Df(X_T)\|_{L^2(0,T)}^2]/\var{f(X_T)}$ in
Theorem~\ref{thm:mean-dimension-limit}.

Table~\ref{tab:exact-mean-dimension} reports four choices of $f$.
Their associated limiting mean dimensions range from a value close
to one for $\sin(0.4X_1)$ to essentially $100$ for $\sin(10X_1)$.

\begin{table}[H]
\caption{Mean dimensions $d_{\rm mean}^{(m)}(f)$ and
their limits for $X_1=W_1$.}
\label{tab:exact-mean-dimension}
\centering
\small
\begin{tabular}{lrrrrr}
\hline
Function $f$ & $m=16$ & $m=64$ & $m=256$ & $m=1024$ & $d_{\rm mean}^{(\infty)}(f)$\\
\hline
$\sin(0.4X_1)$ & 1.0077 & 1.0083 & 1.0085 & 1.0085 & 1.0085\\
$\cos(X_1)$ & 2.0765 & 2.1418 & 2.1584 & 2.1626 & 2.1640\\
$e^{-X_1^2}$ & 2.8388 & 3.0603 & 3.1209 & 3.1364 & 3.1416\\
$\sin(10X_1)$ & 15.9691 & 50.5849 & 82.7817 & 95.2723 & 100.0000\\
\hline
\end{tabular}
\end{table}

These exact values illustrate the convergence in
Theorem~\ref{thm:mean-dimension-limit}: for each displayed function $f$, its
 mean dimension approaches the corresponding limiting value $\E[\|Df(X_T)\|_{L^2(0,T)}^2]/\var{f(X_T)}$  as
$m$ increases.

\subsection{The Black--Scholes call option}

Although the Black--Scholes model admits the explicit geometric Brownian
motion representation
$X_t=X_0\exp\{(r-\nu^2/2)t+\nu W_t\}$, earlier effective-dimension studies of
option-pricing problems typically construct the integrands directly from this
representation and then apply path-generation or dimension-reduction
techniques \cite{wang2006Effects,wang2009Dimension}.  Here we deliberately use
the EM discretization instead.  The purpose is not to
advocate EM for this particular European call, but to place a classical model
in exactly the EM discretization setting of our theory and to illustrate its
conclusions as the time grid is refined.

We take $X_0=K_0=100$, $r=0.05$, $\nu=0.2$, and $T=1$ in
Example~\ref{ex:black-scholes-call}. Then  $ \widetilde X_{t_m}
    =X_0\prod_{i=1}^m
      \left(1+r\Delta t+\nu\sqrt{\Delta t}\,Z_i\right)$. If $Z_1'$ is an independent copy of
$Z_1$ and $F_1^{(m)}$ denotes the function after replacing $Z_1$ by $Z_1'$,
then \eqref{eq:mean-total-effect} gives $  d_{\rm mean}^{(m)}
    =\frac{m\E[(F^{(m)}-F_1^{(m)})^2]}
    {2\var{F^{(m)}}}.$
We evaluate the conditional variance with respect to $Z_1$ analytically and
estimate the remaining expectation using 16 independent replications, each
with $2^{17}$ antithetic samples. Table~\ref{tab:black-scholes-mean-dimension}
reports the estimates and their standard errors. The limiting value $1.3621$
is evaluated directly from the lognormal moments in
Example~\ref{ex:black-scholes-call}.

\begin{table}[h]
\caption{Mean dimension under Example \ref{ex:black-scholes-call}. Numbers in
parentheses are Monte Carlo standard errors.}
\label{tab:black-scholes-mean-dimension}
\centering
\small
\begin{tabular}{rrrrr}
\hline
$m=16$ & $m=64$ & $m=256$ & $m=1024$
& $d_{\rm mean}^{(\infty)}$\\
\hline
$1.2946\ (0.0016)$ &$1.3303\ (0.0020)$
& $1.3492\ (0.0024)$ & $1.3580\ (0.0018)$
& $1.3621$\\
\hline
\end{tabular}
\end{table}

The mean dimension approaches the finite limit while the
nominal dimension increases. This example numerically
illustrates the conclusion of
Corollary~\ref{cor:lipschitz-payoff}.

We next compare the RMSEs of MC and RQMC for computing $ \E[\max\{\widetilde X_{t_m}-K_0,0\}]$ by \eqref{eq: quadrature}.  Here $N$ is the
number of points in one replication and $r\in\{1,\ldots,16\}$ indexes the
independent replications.  Denote $ \widehat{\mathcal I}_{m,N}^{(r)}$ as the $ r$-th replication of quadrature rule \eqref{eq: quadrature}.
To exclude the EM discretization bias from this comparison, errors are measured
relative to the corresponding expectation
$\mathcal I_m:=\E[F^{(m)}(\bm Z)]$.  We report the RMSE $ \{
    \frac1{16}\sum_{r=1}^{16}
    (
    \widehat{\mathcal I}_{m,N}^{(r)}-\mathcal I_m
    )^2
    \}^{1/2}.$

\begin{figure}[ht]
\centering
\begin{minipage}[t]{0.48\textwidth}
    \centering
    \includegraphics[width=\linewidth]{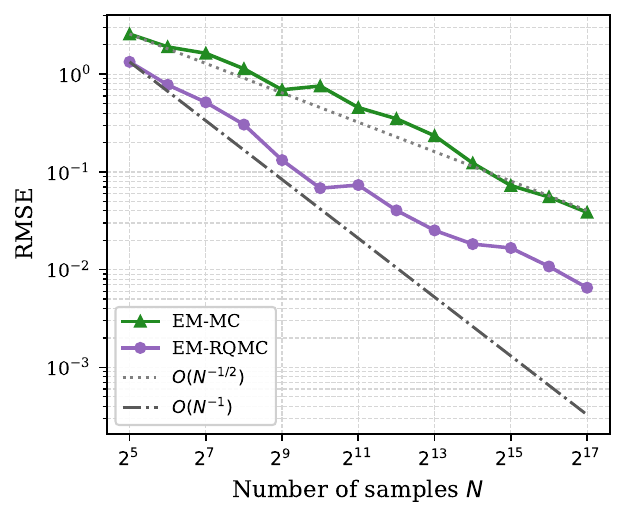}
    \smallskip
    \textnormal{(a)} MC and RQMC at $m=64$.
\end{minipage}\hfill
\begin{minipage}[t]{0.48\textwidth}
    \centering
    \includegraphics[width=\linewidth]{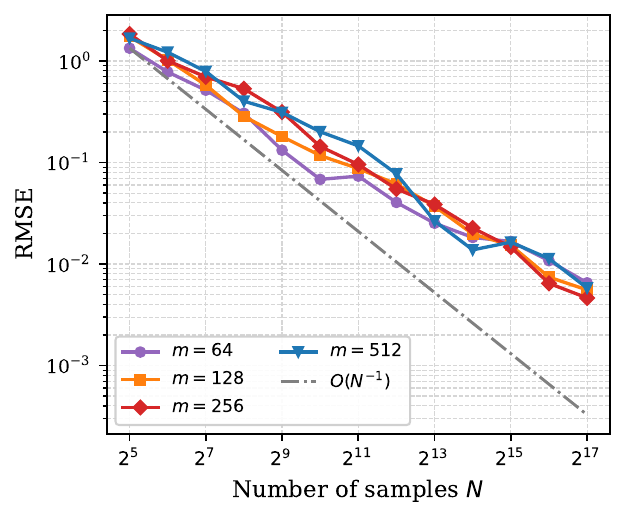}
    \smallskip
    \textnormal{(b)} RQMC across EM grid sizes.
\end{minipage}
\caption{RMSEs for
Example~\ref{ex:black-scholes-call}. Panel~\textnormal{(a)} compares MC and
RQMC at $m=64$; panel~\textnormal{(b)} compares RQMC for $m=64$, $128$, $256$,
and $512$. Each RMSE uses 16 independent replications.}
\label{fig:black-scholes-qmc-effect}
\end{figure}

Figure~\ref{fig:black-scholes-qmc-effect}(a) compares MC and RQMC for
$m=64$. RQMC has a smaller RMSE over the displayed range of sample sizes.
Panel~(b) compares RQMC for $m=64,128,256$, and $512$. The four curves remain
close as the nominal dimension increases, and there is no
clear deterioration in RQMC performance over the displayed grid refinements.

This behavior is consistent with the effective dimension results established
in this paper. QMC performance is governed not only by the nominal number of
Gaussian coordinates but also by how the variance is distributed among their
interactions. For the Black--Scholes European call case,
Corollary~\ref{cor:lipschitz-payoff} gives eventual boundedness of both the
superposition and mean dimensions, while
Table~\ref{tab:black-scholes-mean-dimension} shows that the mean
dimension remains close to the limiting value $1.3621$. Correspondingly, the
high nominal dimension resulting from the EM discretization does not translate
into a comparable deterioration in the observed RQMC performance. Together
with the improvement of RQMC over MC in panel~(a), these results provide
numerical evidence that boundedness of the effective dimension and the small
mean dimension help explain why RQMC can remain effective for finely
discretized SDEs.

\subsection{An overdamped Langevin equation}
\label{sec:numerical-langevin}

Overdamped Langevin dynamics is widely used for both global optimization
and sampling. With a suitable cooling schedule, it gives a diffusion-based
simulated-annealing method for finding global minimizers
\cite{geman1986diffusions}. At a fixed inverse temperature $\beta$, the
diffusion associated with a confining potential $V$ has the Gibbs invariant
distribution
$\pi_\beta(\dd x)=Z_\beta^{-1}e^{-\beta V(x)}\dd x$, where $Z_\beta$ is the
normalizing constant; this provides the basis for Langevin sampling
\cite{pavliotis2014stochastic}. As $\beta$ increases, $\pi_\beta$ concentrates
near the global minimizers of $V$. We consider the following Langevin SDE
\begin{equation}
\label{eq:nonlinear-numerical-sde}
    \dd X_t
    =-V'(X_t)\,\dd t+\sqrt{\frac{2}{\beta}}\,\dd W_t, \qquad X_0=0,
\end{equation}
where $   V(x):=\sqrt{1+x^2}-\frac{2x^2}{1+x^2}, \beta=8.$
The potential $V$ is even and confining, with two minima at
$\pm\sqrt{4^{2/3}-1}$ separated by a local maximum at the origin. We take
$T=1$ and $f(x)=1+\frac12\tanh(x)$. Equivalently,
$b(x)=-x/\sqrt{1+x^2}+4x/(1+x^2)^2$ and $\sigma=1/2$.
The functions $b$, $\sigma$, and $f$, together with all their derivatives,
are bounded, so Assumption~\ref{ass:main-results} holds for every fixed $K$.

\begin{figure}[ht]
\centering
\begin{minipage}[t]{0.48\textwidth}
    \centering
    \includegraphics[width=\linewidth]{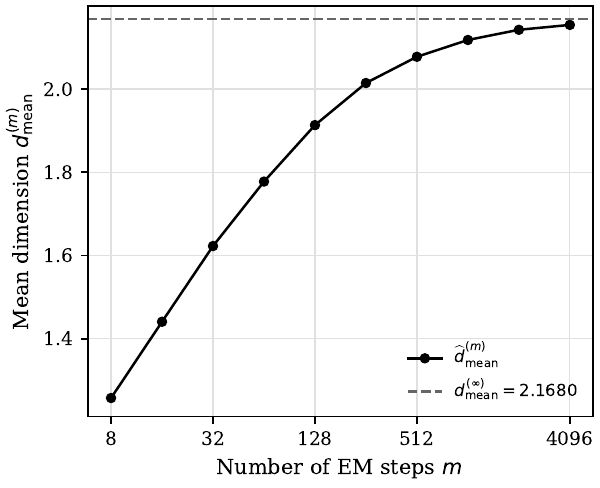}
    \smallskip
    \textnormal{(a)} Mean dimension.
\end{minipage}\hfill
\begin{minipage}[t]{0.48\textwidth}
    \centering
    \includegraphics[width=\linewidth]{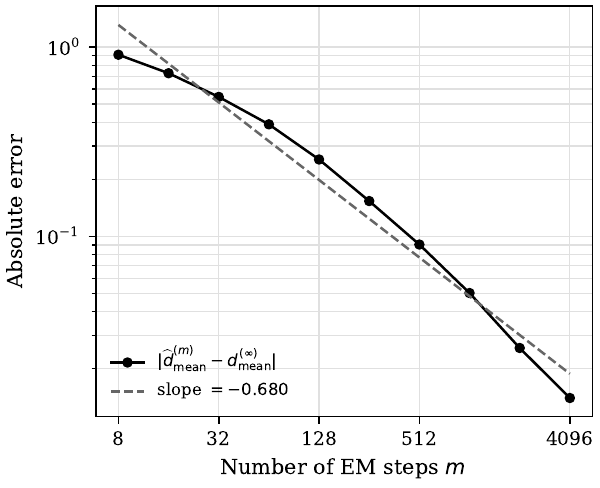}
    \smallskip
    \textnormal{(b)} Absolute error.
\end{minipage}
\caption{Estimated mean dimension
$\widehat d_{\rm mean}^{(m)}$ for the Langevin example
\eqref{eq:nonlinear-numerical-sde}.}
\label{fig:nonlinear-mean-dimension}
\end{figure}

Using the backward Kolmogorov method in
Appendix~\ref{sm: continuous mean dimension} gives
{\small
\begin{equation}\label{eq:nonlinear-continuous-mean-dimension-value}
\begin{aligned}
    \E[f(X_1)]&=1.0000000,
    &\var{f(X_1)}&=0.1033529,\\
    \E[\|Df(X_1)\|_{L^2(0,1)}^2]&=0.2240724,
    &d_{\rm mean}^{(\infty)}&=2.1680321.
\end{aligned}
\end{equation}
}
We compute the mean dimensions using the backward recursions
and the correction $Q_m-N_m$ in
Appendix~\ref{sec:supp-finite-grid-mean-dimension}. For $m=8,16,\ldots,4096$, the estimated mean dimensions $\widehat d_{\rm mean}^{(m)}$  increase from
$1.2575$ to $2.1540$. At the finest level,
$\widehat d_{\rm mean}^{(4096)}=2.1540132$, its absolute error is
$1.40\times10^{-2}$, and its Monte Carlo standard error is
$3.01\times10^{-4}$. Figure~\ref{fig:nonlinear-mean-dimension} shows this
convergence. The fitted empirical rate $m^{-0.680}$ is compatible with the
$O((\Delta t)^{1/2})$ bound in Theorem~\ref{thm:mean-dimension-limit}.

Table~\ref{tab:nonlinear-first-order-variance} reports the first-order ANOVA variances and Wiener--It\^o chaos variance, computed by the backward--forward
procedure in Appendix~\ref{sec:supp-first-order-variance}. The ratio $V_1^{(m)}/\sigma_m^2$ exceeds $0.8$ on every
displayed finite grid; hence $d_{\rm sup}^{(m)}(0.2)=1$ for
$m=8,64,512$, and $4096$.

\begin{table}[h]
\caption{First-order variance convergence for the overdamped Langevin
example \eqref{eq:nonlinear-numerical-sde}.}
\label{tab:nonlinear-first-order-variance}
\centering
\small
\begin{tabular}{rrrrr}
\hline
$m$ & $\sigma_m^2$ & $V_1^{(m)}$ & $V_1^{(m)}/\sigma_m^2$
& $\lvert V_1^{(m)}-V_1^{(\infty)}\rvert$\\
\hline
$8$     & $0.0970263$ & $0.0839685$ & $0.8654$ & $1.53\times10^{-3}$\\
$64$     & $0.1025890$ & $0.0852452$ & $0.8309$ & $2.55\times10^{-4}$\\
$512$    & $0.1032579$ & $0.0854663$ & $0.8277$ & $3.36\times10^{-5}$\\
$4096$   & $0.1033411$ & $0.0854951$ & $0.8273$ & $4.90\times10^{-6}$\\
$\infty$ & $0.1033529$ & $0.0855000$ & $0.8273$ & ---\\
\hline
\end{tabular}
\end{table}

\begin{figure}[ht]
\centering
\begin{minipage}[t]{0.49\textwidth}
    \centering
    \includegraphics[width=\linewidth]{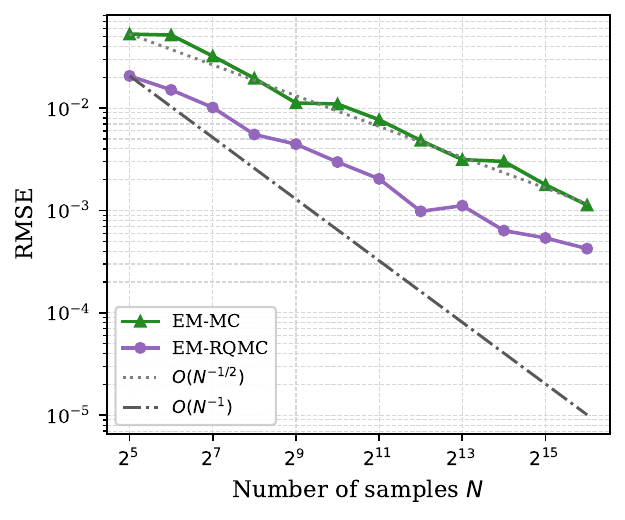}
    \smallskip
    \textnormal{(a)} MC and RQMC at $m=64$.
\end{minipage}\hfill
\begin{minipage}[t]{0.49\textwidth}
    \centering
    \includegraphics[width=\linewidth]{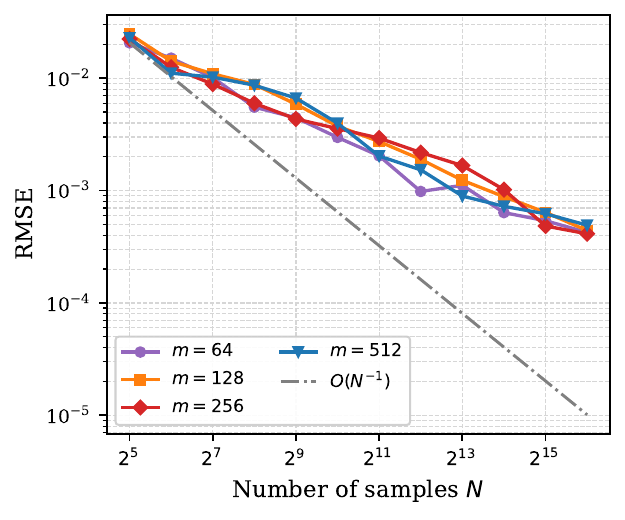}
    \smallskip
    \textnormal{(b)} RQMC across EM grid sizes.
\end{minipage}
\caption{RMSEs for the overdamped Langevin example
\eqref{eq:nonlinear-numerical-sde}. Panel~\textnormal{(a)} compares MC and
RQMC at $m=64$; panel~\textnormal{(b)} compares RQMC for $m=64$, $128$, $256$,
and $512$. Each RMSE uses 16 independent replications.}
\label{fig:nonlinear-qmc-effect}
\end{figure}

Using the same RMSE definition and 16-replication setup as
in the preceding subsection, Figure~\ref{fig:nonlinear-qmc-effect}(a) compares
MC and RQMC for $m=64$, and panel~(b) compares RQMC for
$m=64,128,256$, and $512$. The reference expectations
$U_{1,m}(0)$ are computed as described in
Appendix~\ref{sec:supp-finite-grid-mean-dimension}. RQMC has smaller RMSE at every displayed sample
size in panel~(a), while the four curves in panel~(b) remain of the same order
and show no systematic deterioration as the nominal dimension increases.

\section{Conclusion}

We studied the effective dimension of the function arising from Euler--Maruyama discretizations using
ANOVA decomposition and Malliavin calculus.
Under Assumption~\ref{ass:main-results}, we proved that, for each fixed
order $1\le k\le K$, the corresponding ANOVA variance converges at rate
$O(m^{-1/2})$ to the variance of the $k$-th Wiener--It\^o chaos of $f(X_T)$.
We further proved that the ANOVA mean dimension
converges at rate $O(m^{-1/2})$ to the limit
$\E[\|Df(X_T)\|_{L^2(0,T)}^2]/\var{f(X_T)}$.
Under substantial weaker regularity conditions, we obtained the same
fixed-order variance limits and the superposition bound. The additional
$\mathbb D^{1,2}$ convergence condition yields the mean dimension limit.
Thus, both the superposition effective dimension and the mean dimension
remain bounded as $m\to\infty$ under the respective assumptions. Since a small effective dimension indicates that most of the variance is concentrated in low-order interactions, these results help explain why QMC performance can remain stable under grid refinement despite the increasing nominal dimension. Numerical examples illustrate
these results and show that
RQMC retains a lower observed RMSE than MC over the tested grid sizes. It is desired to establish a rigorous QMC error bound with a convergence rate independent of the number $m$ of time steps in the EM discretization and faster than the MC rate. This is left for future work.

\section*{Acknowledgments}
The authors are deeply grateful to Prof. Art B. Owen for his careful
reading of an earlier version of the manuscript and for his detailed and
constructive comments, particularly on the mean dimension part and the
assumptions for convergence. These comments have greatly improved
the quality of this work.

\appendix

\section{Proof of Proposition~\ref{prop:main-analytic-inputs}}
\label{app:verification-main-analytic-inputs}

\begin{proof}
A constant $C$ may change from line to line and may depend on $K$, $p$,
$q$, $T$, $x_0$, the $C_b^{K+1}$ bounds of $b$ and $\sigma$, and the constant $C_f$ in the definition of
$C_p^{K+1}(\R)$, but not on $m$ or any grid index.
The notation $C_{r,p}$ displays the dependence on $r$ and $p$. For $n\ge1$,
write $1{:}n:=\{1,\ldots,n\}$, and let $\Pi_r$ be the set of partitions of
$1{:}r$.

\noindent\textbf{Step 1: Exact solution and its Malliavin derivatives.}
The bounded first spatial derivatives of $b$ and $\sigma$ imply global
Lipschitz continuity in $x$. Thus the SDE has a unique strong solution and,
for every fixed $p\ge2$,
\[
    \sup_{0\le t\le T}\E[|X_t|^p]<\infty .
\]
The standard Malliavin differentiability theorem for SDEs
\cite{nualart2006Malliavin} gives $X_t\in\mathbb D^{K+1,p}$. Its first
derivative is zero for $s>t$, while for $s\le t$ it satisfies
\begin{equation}\label{eq:app-first-malliavin}
    D_sX_t
    =
    \sigma(s,X_s)
    +
    \int_s^t \partial_x b(u,X_u)D_sX_u\,\dd u
    +
    \int_s^t \partial_x\sigma(u,X_u)D_sX_u\,\dd W_u .
\end{equation}

For $r\ge1$, define 
$\mathcal S_r:=\{(s_1,\ldots,s_r)\in[0,T]^r:
0\le s_1<\cdots<s_r\le T\}$.
We next derive the equation for derivatives of order $r\ge2$. By symmetry,
it is enough to take $\bm s\in\mathcal S_r$. Write
$\bm s:=(s_1,\ldots,s_r)$,
$\bar{\bm s}:=\max_{\ell\in1{:}r}s_\ell=s_r$, and
$D_{\bm s}^r:=D_{s_1}\cdots D_{s_r}$. For $B\subseteq1{:}r$, let
$\bm s_B:=(s_\ell)_{\ell\in B}$ in increasing position order. If $Y$ is
one-dimensional and $g$ is smooth, the Malliavin chain rule is
\begin{equation}\label{eq:app-faa-di-bruno}
    D_{\bm s}^r g(t,Y_t)
    =
    \sum_{\pi\in\Pi_r}
    \partial_x^{|\pi|}g(t,Y_t)
    \prod_{B\in\pi}D_{\bm s_B}^{|B|}Y_t ,
\end{equation}
where $|\pi|$ is the number of blocks of $\pi$.

For $g\in\{b,\sigma\}$, we have
\begin{equation}\label{eq:app-exact-remainder}
    D_{\bm s}^r g(u,X_u)
    =
    \partial_x g(u,X_u)D_{\bm s}^rX_u
    +
    R_r^g(u,\bm s),
\end{equation}
where $R_1^g:=0$ and, for $r\ge2$,
\[
    R_r^g(u,\bm s)
    :=
    \sum_{\substack{\pi\in\Pi_r\\|\pi|\ge2}}
    \partial_x^{|\pi|}g(u,X_u)
    \prod_{B\in\pi}D_{\bm s_B}^{|B|}X_u .
\]
Thus every Malliavin derivative in $R_r^g$ has order at most $r-1$.

Denote
\begin{equation}\label{eq:app-exact-boundary}
    B_r(\bm s)
    :=
    \begin{cases}
    \sigma(s_1,X_{s_1}), & r=1,\\[1mm]
    D_{s_1,\ldots,s_{r-1}}^{r-1}\sigma(s_r,X_{s_r}), & r\ge2.
    \end{cases}
\end{equation}
For $r\ge2$, formula \eqref{eq:app-faa-di-bruno} with the positions
$1{:}(r-1)$ gives
\[
    B_r(\bm s)
    =
    \sum_{\pi\in\Pi_{r-1}}
    \partial_x^{|\pi|}\sigma(s_r,X_{s_r})
    \prod_{B\in\pi}D_{\bm s_B}^{|B|}X_{s_r}.
\]
Consequently, \eqref{eq:app-exact-remainder} applied to the SDE yields, for
$t\in[\bar{\bm s},T]$,
\begin{equation}\label{eq:app-high-malliavin}
\begin{aligned}
    D_{\bm s}^rX_t
    &=
    B_r(\bm s)
    +
    \int_{\bar{\bm s}}^t
    \left[
    \partial_x b(u,X_u)D_{\bm s}^rX_u
    +
    R_r^b(u,\bm s)
    \right]\,\dd u\\
    &\quad+
    \int_{\bar{\bm s}}^t
    \left[
    \partial_x\sigma(u,X_u)D_{\bm s}^rX_u
    +
    R_r^\sigma(u,\bm s)
    \right]\,\dd W_u .
\end{aligned}
\end{equation}

We now prove the moment bound by induction on $r$, simultaneously for all
fixed moment exponents. For $r=1$,  the boundedness of $\sigma$, $\partial_x b$, BDG applied to
\eqref{eq:app-first-malliavin}, and Gronwall's inequality give
\[
    \sup_{0\le s\le T}
    \E\left[\sup_{s\le t\le T}|D_sX_t|^p\right]\le C_{1,p}.
\]
Fix $r\ge2$ and assume that, for every $1\le q<r$ and every fixed $\nu\ge2$,
\[
    \operatorname*{ess\,sup}_{\bm u\in\mathcal S_q}
    \E\left[
    \sup_{u_q\le t\le T}|D_{\bm u}^qX_t|^{\nu}
    \right]
    \le C_{q,\nu}.
\]
Each product in $B_r$ or $R_r^g$ has at most $r$ factors. H\"older's
inequality, the induction hypothesis, and the
bounded derivatives of $b$ and $\sigma$ therefore give
\[
\begin{aligned}
    \operatorname*{ess\,sup}_{\bm s\in\mathcal S_r}
    \E[|B_r(\bm s)|^p]
    &\le C_{r,p},\\
    \operatorname*{ess\,sup}_{\bm s\in\mathcal S_r}
    \sup_{\bar{\bm s}\le u\le T}
    \E\!\left[
    |R_r^b(u,\bm s)|^p+|R_r^\sigma(u,\bm s)|^p
    \right]
    &\le C_{r,p}.
\end{aligned}
\]
BDG applied to \eqref{eq:app-high-malliavin} now yields, for
$v\in[\bar{\bm s},T]$,
\[
    \E\left[\sup_{\bar{\bm s}\le t\le v}|D_{\bm s}^rX_t|^p\right]
    \le
    C_{r,p}
    +
    C_{r,p}\int_{\bar{\bm s}}^v
    \E\left[\sup_{\bar{\bm s}\le w\le u}|D_{\bm s}^rX_{w}|^p\right]\dd u .
\]
Gronwall's inequality closes the induction:
\begin{equation}\label{eq:app-exact-derivative-moment}
    \operatorname*{ess\,sup}_{\bm s\in\mathcal S_r}
    \E\left[\sup_{\bar{\bm s}\le t\le T}|D_{\bm s}^rX_t|^p\right]
    \le C_{r,p},
    \qquad 1\le r\le K+1 .
\end{equation}

By symmetry of the Malliavin kernels, the bound in
\eqref{eq:app-exact-derivative-moment} extends to $\bm s \in [0,T]^r$.

Since $f\in C_p^{K+1}(\R)$, the Malliavin chain rule gives
\[
    D_{\bm s}^r f(X_T)
    =
    \sum_{\pi\in\Pi_r}
    f^{(|\pi|)}(X_T)
    \prod_{B\in\pi}D_{\bm s_B}^{|B|}X_T,
    \qquad 1\le r\le K+1.
\]
The bound $|f^{(|\pi|)}(X_T)|\le C(1+|X_T|^q)$,
H\"older's inequality, the state
moments, and \eqref{eq:app-exact-derivative-moment} at sufficiently high
fixed moment orders therefore give
\[
    f(X_T)\in\mathbb D^{K+1,p},
    \qquad
    \operatorname*{ess\,sup}_{\bm s\in[0,T]^r}
    \E[|D_{\bm s}^rf(X_T)|^p]\le M_{r,p}^p,
    \quad 1\le r\le K+1.
\]
This proves the first bound in \eqref{eq:uniform-malliavin-moments}.

\noindent\textbf{Step 2: EM state and its discrete Malliavin derivatives.}
Set $\mathcal F_i:=\mathcal F_{t_i}$. The EM scheme is 
\[
    \widetilde X_{t_{i+1}}
    =
    \widetilde X_{t_i}
    +b(t_i,\widetilde X_{t_i})\Delta t
    +\sigma(t_i,\widetilde X_{t_i})\Delta W_{t_{i+1}}.
\]
Since $b$ and $\sigma$ are bounded, summing the EM recursion and
applying the discrete BDG inequality gives, for every fixed $p\ge2$,
\begin{equation}\label{eq:app-em-state-moment}
    \sup_{m\ge1}\sup_{0\le i\le m}\E[|\widetilde X_{t_i}|^p]\le C_p .
\end{equation}

Fix a tuple $J=(j_1,\ldots,j_r)\in(1{:}m)^r$. Write
$D_J^{r}:=D_{t_{j_1},\ldots,t_{j_r}}^{r}$ and $  Y_i^J:=D_J^{r}\widetilde X_{t_i} .$
The Malliavin derivative gives
$D_{t_j}\Delta W_{t_{i+1}}=\1_{\{j=i+1\}}$. We set $Y_0^J:=0$ and
$Y_i^J:=0$ if some $j_\ell>i$; otherwise $Y_i^J$ is
$\mathcal F_i$-measurable.

Define
\[
    \Gamma_i
    :=
    1+\partial_x b(t_i,\widetilde X_{t_i})\Delta t
      +\partial_x\sigma(t_i,\widetilde X_{t_i})\Delta W_{t_{i+1}}.
\]
For $r=1$ and $J=(j)$, direct differentiation of one EM step gives
$Y_{i+1}^j=\Gamma_iY_i^j+
\1_{\{j=i+1\}}\sigma(t_i,\widetilde X_{t_i})$ and therefore
\[
    Y_m^j
    =
    \sigma(t_{j-1},\widetilde X_{t_{j-1}})
    \prod_{k=j}^{m-1}\Gamma_k ,
\]
where an empty product equals one. 

For general $r$, define $J_B:=(j_\ell)_{\ell\in B}$ for
$B\subseteq1{:}r$, keeping the position order. For $g\in\{b,\sigma\}$, the
finite-dimensional Faa di Bruno' formula is
\begin{equation}\label{eq:app-em-faa}
    D_J^{r}\!\left[g(t_i,\widetilde X_{t_i})\right]
    =
    \sum_{\pi\in\Pi_r}
    \partial_x^{|\pi|}g(t_i,\widetilde X_{t_i})
    \prod_{B\in\pi}Y_i^{J_B}.
\end{equation}
Separate the one-block partition:
\begin{equation}\label{eq:app-em-remainder}
    D_J^{r}\!\left[g(t_i,\widetilde X_{t_i})\right]
    =
    \partial_x g(t_i,\widetilde X_{t_i})Y_i^J
    +
    R_i^{g,J},
\end{equation}
where $R_i^{g,J}:=0$ for $r=1$, while for $r\ge2$,
\begin{equation}\label{eq:app-em-remainder-expansion}
    R_i^{g,J}
    :=
    \sum_{\substack{\pi\in\Pi_r\\|\pi|\ge2}}
    \partial_x^{|\pi|}g(t_i,\widetilde X_{t_i})
    \prod_{B\in\pi}Y_i^{J_B}.
\end{equation}

For $\ell\in1{:}r$, set
$J_{\widehat\ell}:=(j_1,\ldots,j_{\ell-1},j_{\ell+1},\ldots,j_r)$ and
$D_{\emptyset}^{0}g:=g$. The product rule gives
\begin{equation}\label{eq:app-em-derivative-recursion}
\begin{aligned}
    Y_{i+1}^J
    &=
    Y_i^J
    +
    \Delta tD_J^{r}\!\left[b(t_i,\widetilde X_{t_i})\right]
    +
    \Delta W_{t_{i+1}}
    D_J^{r}\!\left[\sigma(t_i,\widetilde X_{t_i})\right]\\
    &\quad+
    \sum_{\ell:\,j_\ell=i+1}
    D_{J_{\widehat\ell}}^{r-1}
    \!\left[\sigma(t_i,\widetilde X_{t_i})\right].
\end{aligned}
\end{equation}
Note that
$D_{t_{i+1}}\sigma(t_i,\widetilde X_{t_i})=0$. If $i+1$
occurs at least twice in $J$, then every $J_{\widehat\ell}$ with
$j_\ell=i+1$ still contains $i+1$, and hence every term in the last sum of
\eqref{eq:app-em-derivative-recursion} is zero.

Set $n_i^J:=\#\{\ell:j_\ell=i+1\}$; then
$\sum_{i=0}^{m-1}n_i^J=r$.
Substitution of \eqref{eq:app-em-remainder} into
\eqref{eq:app-em-derivative-recursion} yields the recursion used below:
\begin{equation}\label{eq:app-em-linear-source}
    Y_{i+1}^J
    =
    \Gamma_iY_i^J
    +
    \Delta tR_i^{b,J}
    +
    \Delta W_{t_{i+1}}R_i^{\sigma,J}
    +
    \sum_{\ell:\,j_\ell=i+1}
    D_{J_{\widehat\ell}}^{r-1}
    \!\left[\sigma(t_i,\widetilde X_{t_i})\right].
\end{equation}

We prove the estimate by induction on $r$, simultaneously for every fixed
moment exponent. For the induction step, assume that for every $1\le q<r$ and
every fixed $\nu\ge2$,
\[
    \sup_{m\ge1}\sup_{L\in(1{:}m)^q}\sup_{0\le i\le m}
    \E[|Y_i^L|^{\nu}]\le C_{q,\nu}.
\]
For $r=1$, $R_i^{b,J}=R_i^{\sigma,J}=0$, and the last sum in
\eqref{eq:app-em-linear-source} is
$\1_{\{j_1=i+1\}}\sigma(t_i,\widetilde X_{t_i})$. Its moments are bounded by the boundedness of $\sigma$. For $r\ge2$, every
partition in \eqref{eq:app-em-remainder-expansion} has $|\pi|\ge2$; hence
$|B|\le r-1$ for every $B\in\pi$, and the induction hypothesis bounds every
$Y_i^{J_B}$ in $R_i^{g,J}$.
For $r\ge2$, applying \eqref{eq:app-em-faa} with order $r-1$ to the
derivatives in the last sum of \eqref{eq:app-em-linear-source}, followed by
H\"older's inequality, gives
\begin{equation}\label{eq:app-em-remainder-moment}
\begin{aligned}
    \sup_{m\ge1}\sup_{0\le i\le m-1}\sup_{J\in(1{:}m)^r}
    \E[|R_i^{b,J}|^p+|R_i^{\sigma,J}|^p]
    &\le C_{r,p},\\
    \E\!\left[
    \left|
    \sum_{\ell:\,j_\ell=i+1}
    D_{J_{\widehat\ell}}^{r-1}
    \!\left[\sigma(t_i,\widetilde X_{t_i})\right]
    \right|^p
    \right]
    &\le C_{r,p}n_i^J .
\end{aligned}
\end{equation}
For the second bound, the sum has $n_i^J$ terms, and each
$D_{J_{\widehat\ell}}^{r-1}[\sigma(t_i,\widetilde X_{t_i})]$ has $p$th
moment bounded by $C_{r,p}$. Since
$|\sum_{\ell=1}^n x_{\ell}|^p
\le n^{p-1}\sum_{\ell=1}^n|x_{\ell}|^p$, its $p$th moment is
at most $C_{r,p}(n_i^J)^p\le C_{r,p}n_i^J$; here $0\le n_i^J\le r$, and the
factor $r^{p-1}$ is absorbed into $C_{r,p}$.

We use the following conditional estimate. Let
$a,c,Y,U,V$ be $\mathcal F_i$-measurable with $|a|+|c|\le L_0$, and set
$\xi:=\Delta t(aY+U)+\Delta W_{t_{i+1}}(cY+V)$. The Taylor inequality
\[
    |Y+\xi|^p
    \le
    |Y|^p+p|Y|^{p-2}Y\xi
    +C_p\left(|Y|^{p-2}\xi^2+|\xi|^p\right)
\]
is combined with
\[
\begin{aligned}
    \E[\xi\mid\mathcal F_i]
        &=\Delta t(aY+U),\\
    \E[\xi^2\mid\mathcal F_i]
        &=\Delta t(cY+V)^2+(\Delta t)^2(aY+U)^2,\\
    \E[|\xi|^p\mid\mathcal F_i]
        &\le C_{p,T}\Delta t\left(|Y|^p+|U|^p+|V|^p\right).
\end{aligned}
\]
Young's inequality then gives
\begin{equation}\label{eq:app-conditional-stability}
\begin{aligned}
    &\E\left[
    \left|
    (1+a\Delta t+c\Delta W_{t_{i+1}})Y
    +\Delta tU+\Delta W_{t_{i+1}}V
    \right|^p
    \,\middle|\,\mathcal F_i
    \right]\\
    &\qquad\le
    (1+C\Delta t)|Y|^p
    +C\Delta t\left(1+|U|^p+|V|^p\right).
\end{aligned}
\end{equation}
This estimate preserves the one-step factor $1+C\Delta t$.

Set
$\overline Y_{i+1}^J:=\Gamma_iY_i^J+\Delta t R_i^{b,J}
+\Delta W_{t_{i+1}}R_i^{\sigma,J}$. If $n_i^J=0$, then
$Y_{i+1}^J=\overline Y_{i+1}^J$, so
\eqref{eq:app-conditional-stability} and
\eqref{eq:app-em-remainder-moment} imply
\[
    \E[|Y_{i+1}^J|^p]
    \le(1+C\Delta t)\E[|Y_i^J|^p]+C\Delta t .
\]
If $n_i^J>0$, apply $|x+y|^p\le2^{p-1}(|x|^p+|y|^p)$ to
$\overline Y_{i+1}^J$ and the last sum in \eqref{eq:app-em-linear-source}. Together
with \eqref{eq:app-em-remainder-moment}, this gives
\[
    \E[|Y_{i+1}^J|^p]
    \le C_{r,p}\left(1+\E[|Y_i^J|^p]\right).
\]
Since
$\#\{i\in0{:}(m-1):n_i^J>0\}\le\sum_{i=0}^{m-1}n_i^J=r$, the estimate for
$n_i^J>0$ is used at most $r$ times. Discrete Gronwall applied between these
steps therefore gives
\begin{equation}\label{eq:app-em-derivative-moment}
    \sup_{m\ge1}
    \sup_{J\in(1{:}m)^r}
    \sup_{0\le i\le m}
    \E[|Y_i^J|^p]\le C_{r,p},
    \qquad 1\le r\le K+1 .
\end{equation}
This is the required uniform moment bound for the EM state derivatives.

For each fixed $m$, the EM recursion gives
$F^{(m)}\in C_p^{K+1}(\R^m)$. The Malliavin chain rule in Gaussian
coordinates gives
$f(\widetilde X_{t_m})\in\mathbb D^{K+1,p}$ and the classical identity
\eqref{eq:discrete-malliavin-scaling}. Thus the Fa\`a di Bruno formula gives
\[
    D_J^{r}f(\widetilde X_{t_m})
    =
    \sum_{\pi\in\Pi_r}
    f^{(|\pi|)}(\widetilde X_{t_m})
    \prod_{B\in\pi}Y_m^{J_B}.
\]
For $\ell:=|\pi|$, H\"older's inequality, the polynomial bound for
$f^{(\ell)}$, and \eqref{eq:app-em-state-moment} and \eqref{eq:app-em-derivative-moment}
at sufficiently high fixed moment orders give
\[
\begin{aligned}
    &\E\left[
      |f^{(\ell)}(\widetilde X_{t_m})|^p
      \prod_{B\in\pi}|Y_m^{J_B}|^p
    \right]\\
    &\quad\le
    C\E\left[(1+|\widetilde X_{t_m}|^q)^{p(\ell+1)}\right]^{1/(\ell+1)}
    \prod_{B\in\pi}
    \E\left[|Y_m^{J_B}|^{p(\ell+1)}\right]^{1/(\ell+1)}
    \le C_{r,p}.
\end{aligned}
\]
Summing over the finitely many partitions in $\Pi_r$ and enlarging
$M_{r,p}$ if necessary yields
\[
    \sup_{m\ge1}\sup_{J\in(1{:}m)^r}
    \E\!\left[|D_J^{r}f(\widetilde X_{t_m})|^p\right]
    \le M_{r,p}^p,
    \qquad 1\le r\le K+1.
\]
This proves the second bound in \eqref{eq:uniform-malliavin-moments}.

\noindent\textbf{Step 3: Strong convergence of
$f(\widetilde X_{t_m})$ to $f(X_T)$.}
The standard $L^\nu$ strong convergence estimate for EM
\cite[Section~10.6, p.~362]{kloeden1992numerical} gives, for every fixed $\nu\ge2$,
\begin{equation}
\label{eq:app-terminal-state-strong-all-moments}
    \E[|\widetilde X_{t_m}-X_T|^\nu]
    \le C_\nu(\Delta t)^{\nu/2}.
\end{equation}
Since $f'$ has polynomial growth, the mean value theorem,
H\"older's inequality, and the state moment bounds from Steps~1--2 yield
\eqref{eq:payoff-strong-rate} from
\eqref{eq:app-terminal-state-strong-all-moments} with $\nu=4$.

\noindent\textbf{Step 4: Strong convergence of the first Malliavin
derivative.}
Let $\eta(0):=0$ and $\eta(t):=t_i$ for
$t\in(t_i,t_{i+1}]$, $0\le i\le m-1$. Introduce the continuous EM interpolation
\[
    \widehat X_t
    :=x_0+
    \int_0^t b(\eta(u),\widehat X_{\eta(u)})\,\dd u
    +\int_0^t\sigma(\eta(u),\widehat X_{\eta(u)})\,\dd W_u .
\]
At every grid point, $\widehat X_{t_i}=\widetilde X_{t_i}$.
The standard EM strong error estimates gives, for every
fixed $p\ge2$,
\begin{equation}\label{eq:app-continuous-em-strong-rate}
    \sup_{0\le t\le T}
    \E[|\widehat X_t-X_t|^p]
    +
    \sup_{0\le t\le T}
    \E[|\widehat X_t-\widehat X_{\eta(t)}|^p]
    \le C_p(\Delta t)^{p/2} .
\end{equation}

For almost every $s\in[0,T]$, set
$U_{s,t}:=D_sX_t$ and $\widehat U_{s,t}:=D_s\widehat X_t$, with both
processes equal to zero for $t<s$. The exact derivative satisfies
\eqref{eq:app-first-malliavin}, whereas differentiation of the continuous EM
interpolation gives, for $t\ge s$,
\begin{equation}\label{eq:app-em-first-malliavin}
\begin{aligned}
    \widehat U_{s,t}
    =\sigma(\eta(s),\widehat X_{\eta(s)})&+
    \int_s^t
    \partial_x b(\eta(u),\widehat X_{\eta(u)})
    \widehat U_{s,\eta(u)}\,\dd u\\
    &+
    \int_s^t
    \partial_x\sigma(\eta(u),\widehat X_{\eta(u)})
    \widehat U_{s,\eta(u)}\,\dd W_u .
\end{aligned}
\end{equation}
At $t=T$, the formula in \eqref{eq:app-em-first-malliavin} coincides with
the Malliavin derivative in
\eqref{eq:discrete-malliavin-scaling}.

Fix $p\ge2$, and set $e_{s,t}:=\widehat U_{s,t}-U_{s,t}$ and
$\eta_+(s):=\min\{t_j:t_j\ge s\}$. On the initial interval,
$\widehat U_{s,t}=\sigma(\eta(s),\widehat X_{\eta(s)})$ for
$s\le t\le\eta_+(s)$. Thus \eqref{eq:app-first-malliavin},
\eqref{eq:app-continuous-em-strong-rate}, and BDG give, uniformly in $s$,
\begin{equation}\label{eq:app-first-cell-derivative-error}
    \E[|e_{s,\eta_+(s)}|^p]\le C_p(\Delta t)^{p/2}.
\end{equation}

For $g\in\{b,\sigma\}$, write
$a_t^g:=\partial_x g(\eta(t),\widehat X_{\eta(t)})$.
Subtracting \eqref{eq:app-first-malliavin} from
\eqref{eq:app-em-first-malliavin} gives, on $[\eta_+(s),T]$,
\[
    \dd e_{s,t}
    =\bigl(a_t^b e_{s,\eta(t)}+R^b_{s,t}\bigr)\,\dd t
    +\bigl(a_t^\sigma e_{s,\eta(t)}+R^\sigma_{s,t}\bigr)\,\dd W_t,
\]
where the remainder is
\[
    R^g_{s,t}
    :=\bigl(a_t^g-\partial_x g(t,X_t)\bigr)U_{s,t}
      +a_t^g\bigl(U_{s,\eta(t)}-U_{s,t}\bigr).
\]
Equation \eqref{eq:app-first-malliavin} and the derivative moment bounds give,
for $s\le v\le u$,
\begin{equation}\label{eq:app-exact-first-derivative-increment}
    \E[|U_{s,u}-U_{s,v}|^p]\le C_p|u-v|^{p/2}.
\end{equation}
Moreover, the Lipschitz continuity of $\partial_x g$ and
\eqref{eq:app-continuous-em-strong-rate} with exponent $2p$ imply
$\E[|a_t^g-\partial_x g(t,X_t)|^{2p}]\le C_p(\Delta t)^p$.
H\"older's inequality and the uniform $2p$-moments of $U$ therefore yield
$\E[|R^g_{s,t}|^p]\le C_p(\Delta t)^{p/2}$ for almost every
$t\ge\eta_+(s)$, uniformly in $s$.

Set $E_s(t):=\E[\sup_{\eta_+(s)\le v\le t}|e_{s,v}|^p]$.
Since $a^b$ and $a^\sigma$ are bounded, BDG, H\"older's inequality in time,
and \eqref{eq:app-first-cell-derivative-error} give
\[
    E_s(t)\le C_p(\Delta t)^{p/2}
    +C_p\int_{\eta_+(s)}^t E_s(u)\,\dd u .
\]
Gronwall's inequality yields, for every fixed $p\ge2$,
\begin{equation}
\label{eq:app-state-malliavin-strong-all-moments}
    \operatorname*{ess\,sup}_{0\le s\le T}
    \E[|D_s\widetilde X_{t_m}-D_sX_T|^p]
    \le C_p(\Delta t)^{p/2}.
\end{equation}

Since $K\ge1$, the polynomial bounds for $f'$ and $f''$ and the mean
value theorem imply
\[
    |f'(x)|\le C(1+|x|^q),
    \qquad
    |f'(x)-f'(y)|\le C(1+|x|^q+|y|^q)|x-y|.
\]
The Malliavin chain rule gives
\[
    D_sf(\widetilde X_{t_m})
    =f'(\widetilde X_{t_m})D_s\widetilde X_{t_m},
    \qquad
    D_sf(X_T)=f'(X_T)D_sX_T.
\]
H\"older's inequality, the state and derivative moment bounds,
\eqref{eq:app-terminal-state-strong-all-moments}, and
\eqref{eq:app-state-malliavin-strong-all-moments} imply
\[
\begin{aligned}
    &\E\left[
    |D_sf(\widetilde X_{t_m})-D_sf(X_T)|^2
    \right]\\
    &\qquad\le
    C\E\left[
      (1+|\widetilde X_{t_m}|^{2q})
      |D_s\widetilde X_{t_m}-D_sX_T|^2
    \right]\\
    &\qquad\quad+
    C\E\left[
      (1+|\widetilde X_{t_m}|^q+|X_T|^q)^2
      |\widetilde X_{t_m}-X_T|^2|D_sX_T|^2
    \right]
    \le C\Delta t .
\end{aligned}
\]
Integration over $s\in[0,T]$ proves
\eqref{eq:first-malliavin-strong-rate}. Together, Steps~1--4 prove all claims
of Proposition~\ref{prop:main-analytic-inputs}.
\end{proof}

\section{Proofs of Lemmas~\ref{lem:coeff_deriv}--\ref{lem:fixed-degree-repetitions}}
\label{sec:supp-fixed-order-lemmas}

\subsection{Lemma~\ref{lem:coeff_deriv}}
\label{sec:supp-proof-coeff-deriv}

\begin{proof}
Since $ \E[H_\alpha(\bm Z)H_\beta(\bm Z)]
    =
    \delta_{\alpha,\beta}/\alpha!,$
taking the inner product of the Hermite expansion
$F^{(m)}=\sum_{\beta}c_\beta^{(m)}H_\beta$ with $H_\alpha$ gives
\[
    c_\alpha^{(m)}
    =
    \alpha!\,\E[F^{(m)}(\bm Z)H_\alpha(\bm Z)].
\]
For a smooth function whose derivatives have polynomial growth, let
$\varphi_m$ be the standard Gaussian density on $\R^m$. By the definition
of the normalized Hermite polynomials,
\[
    H_\alpha(\bm z)\varphi_m(\bm z)
    =
    \prod_{i=1}^m
    \frac{(-1)^{\alpha_i}}{\alpha_i!}
    \frac{\partial^{\alpha_i}}{\partial z_i^{\alpha_i}}\varphi(z_i).
\]
Thus repeated one-dimensional integration by parts gives
\[
    \E[F^{(m)}(\bm Z)H_\alpha(\bm Z)]
    =
    \frac{1}{\alpha!}
    \E[\partial_{\bm z}^{\alpha}F^{(m)}(\bm Z)].
\]
Multiplying by $\alpha!$ proves \eqref{eq:coeff-deriv-correct}.
The general Sobolev statement follows by approximation with smooth functions
in $W^{|\alpha|,2}(\R^m,\varphi^{\otimes m})$ and continuity of both sides.
\end{proof}

\subsection{Lemma~\ref{lem:trace}}
\label{sec:supp-proof-trace}

\begin{proof}
Fix $J=(j_1,\ldots,j_r)\in u^r$ and let
$\beta=\beta(J)\in\mathbb{N}_0^m$ be the multiplicity vector $ \beta_i:=\#\{\ell:j_\ell=i\}.$
From Lemma~\ref{lem:anova_hermite},
\[
    F_u^{(m)}
    =
    \sum_{\operatorname{supp}(\alpha)=u}c_\alpha^{(m)}H_\alpha.
\]
Since $H_n'=H_{n-1}$ and $H_{-1}$ is interpreted as zero,
\[
    \partial_JH_\alpha
    =
    \begin{cases}
    H_{\alpha-\beta}, & \beta_i\le \alpha_i\ \text{for all }i,\\
    0, & \text{otherwise}.
    \end{cases}
\]
Therefore, using the orthogonality of the Hermite basis,
\[
    \E[(\partial_JF_u^{(m)})^2]
    =
    \sum_{\substack{\operatorname{supp}(\alpha)=u\\ \beta\le \alpha}}
    (c_\alpha^{(m)})^2
    \E[H_{\alpha-\beta}(\bm Z)^2]
    =
    \sum_{\substack{\operatorname{supp}(\alpha)=u\\ \beta\le \alpha}}
    \frac{(c_\alpha^{(m)})^2}{(\alpha-\beta)!}.
\]
Since
\[
    \frac{1}{(\alpha-\beta)!}
    =
    \frac{1}{\alpha!}
    \prod_{i\in u}(\alpha_i)_{\beta_i},
\]
    and since the number of ordered $r$-tuples $J$ with multiplicity vector
    $\beta$ is $r!/\beta!$, summing over all
    ordered $r$-tuples $J\in u^r$ yields
\[
    \sum_{J\in u^r}\E[(\partial_JF_u^{(m)})^2]
    =
    \sum_{\operatorname{supp}(\alpha)=u}
    \frac{(c_\alpha^{(m)})^2}{\alpha!}
    \sum_{\substack{\beta\in\mathbb{N}_0^m,\ 
    \operatorname{supp}(\beta)\subseteq u\\|\beta|=r}}
    \frac{r!}{\beta!}\prod_{i\in u}(\alpha_i)_{\beta_i}.
\]
It remains only to identify the combinatorial sum. By the generalized
Leibniz rule,
\[
    \left.\frac{\dd^r}{\dd x^r}\prod_{i\in u}x^{\alpha_i}\right|_{x=1}
    =
    \sum_{\substack{\beta\in\mathbb{N}_0^m,\ 
    \operatorname{supp}(\beta)\subseteq u\\|\beta|=r}}
    \frac{r!}{\beta!}\prod_{i\in u}(\alpha_i)_{\beta_i}.
\]
The left-hand side is $ \left.\frac{\dd^r}{\dd x^r}x^{|\alpha|}\right|_{x=1}
    =
    (|\alpha|)_r.$
Substituting this identity proves \eqref{eq:trace-identity}.
\end{proof}

\subsection{Lemma~\ref{lem:anova-derivative-bound}}
\label{sec:supp-proof-anova-derivative-bound}

\begin{proof}
Let $S:=\{j_1,\ldots,j_r\}$. Starting from the projection formula
\[
    F_u^{(m)}
    =
    \left(\prod_{j\in u}(I-P_j)\right)
    P_{1{:}m\setminus u}F^{(m)},
\]
differentiate in the coordinates appearing in $J$. Differentiation commutes
with $P_{1{:}m\setminus u}$ and with $I-P_j$ for $j\notin S$. For $j\in S$,
$P_jG$ is independent of $z_j$, and hence
$\partial_j(I-P_j)G=\partial_jG$. It follows that
\[
    \partial_JF_u^{(m)}
    =
    \left(\prod_{j\in u\setminus S}(I-P_j)\right)
    P_{1{:}m\setminus u}\partial_JF^{(m)}.
\]
Both $P_j$ and $I-P_j$ are orthogonal projections on Gaussian $L^2$, so all
operators on the right are contractions. Taking squared $L^2$ norms proves
\eqref{eq:anova-derivative-bound}.
\end{proof}

\subsection{Lemma~\ref{lem:high-degree-tail}}
\label{sec:supp-proof-high-degree-tail}

\begin{proof}
Proposition~\ref{prop:main-analytic-inputs} and
the relation \eqref{eq:discrete-malliavin-scaling} imply
$F^{(m)}\in W^{k+1,2}(\R^m,\varphi^{\otimes m})$.
Lemma~\ref{lem:anova-derivative-bound} therefore verifies the Sobolev
hypothesis of Lemma~\ref{lem:trace} for every component below.
For an integer $n\ge k+1$, $(n)_{k+1}\ge (k+1)!$. Hence, for each
$u$ with $|u|=k$, Lemma~\ref{lem:trace} with $r=k+1$ gives
\[
    \sum_{\substack{\operatorname{supp}(\alpha)=u\\|\alpha|\ge k+1}}
    \frac{(c_\alpha^{(m)})^2}{\alpha!}
    \le
    \frac{1}{(k+1)!}
    \sum_{j_1,\ldots,j_{k+1}\in u}
    \E[(\partial_{j_1}\cdots\partial_{j_{k+1}}F_u^{(m)})^2].
\]
Using Lemma~\ref{lem:anova-derivative-bound} and then
\eqref{eq:discrete-malliavin-scaling}, we obtain
\[
    \E[(\partial_{j_1}\cdots\partial_{j_{k+1}}F_u^{(m)})^2]
    \le
    (\Delta t)^{k+1}
    \E\left[
    \left|D_{t_{j_1},\ldots,t_{j_{k+1}}}^{k+1}
    f(\widetilde X_{t_m})\right|^2
    \right].
\]
By Proposition~\ref{prop:main-analytic-inputs}, the last expectation is
bounded by $M_{k+1,2}^2$, uniformly in $m$ and in the indices. Therefore,
\[
    R_k^{(m)}
    \le
    \binom{m}{k}
    \frac{k^{k+1}M_{k+1,2}^2}{(k+1)!}
    (\Delta t)^{k+1}.
\]
Since $\binom{m}{k}\le m^k/k!$ and $m\Delta t=T$,
\[
    R_k^{(m)}
    \le
    \frac{k^{k+1}T^kM_{k+1,2}^2}{k!(k+1)!}\Delta t.
\]
This proves \eqref{eq:high-degree-tail}.
\end{proof}

\subsection{Lemma~\ref{lem:fixed-degree-repetitions}}
\label{sec:supp-proof-fixed-degree-repetitions}

\begin{proof}
Proposition~\ref{prop:main-analytic-inputs} and
the relation \eqref{eq:discrete-malliavin-scaling} give
$F^{(m)}\in W^{k,2}(\R^m,\varphi^{\otimes m})$.
Fix $\alpha$ with $|\alpha|=k$, and form an ordered tuple
$J(\alpha)=(j_1,\ldots,j_k)$, in which the index $i$ occurs $\alpha_i$ times.
Lemma~\ref{lem:coeff_deriv},
    \eqref{eq:discrete-malliavin-scaling}, and the Cauchy--Schwarz
    inequality give
\[
    |c_\alpha^{(m)}|^2
    \le
    (\Delta t)^k
    \E\left[
    \left|
    D_{t_{j_1},\ldots,t_{j_k}}^{k}f(\widetilde X_{t_m})
    \right|^2
    \right]
    \le
    M_{k,2}^2(\Delta t)^k .
\]
There are $\binom mr\binom{k-1}{r-1}$ multi-indices of total degree $k$ and
support size $r$: choose the support and then a composition of $k$ into $r$
positive parts. Since $\alpha!\ge1$, summing the preceding estimate proves the
first inequality in \eqref{eq:fixed-degree-repetition-bound}. The finite sum is
bounded by a constant depending only on $k$ times $m^{k-1}$. Using
$m\Delta t=T$ gives the second inequality.
\end{proof}

\section{Proof of Theorem~\ref{thm:qualitative-effective-dimension}}
\label{sec:supp-qualitative-effective-dimension}
\begin{proof}
Let $F:=f(X_T)$ and write $F^{(m)}$ for
$F^{(m)}(\bm Z)=f(\widetilde X_{t_m})$.
Recall that the uniform EM grid is 
\[
    \mathscr G:=\{0=t_0<t_1<\cdots<t_m=T\},
    \qquad t_i=i\Delta t,
    \qquad \Delta t=T/m.
\]
Write $\mathcal H=L^2(0,T)$ and use $\|\cdot\|_2$ for the
$L^2(\Omega)$ norm of random variables. Identify $\mathcal H^{\otimes n}$
with $L^2([0,T]^n)$.
Let $I_{m,i}:=(t_{i-1},t_i]$, $i=1,\ldots,m$, and set
\[
    q_{m,i}:=\Delta t^{-1/2}\1_{I_{m,i}},
    \qquad
    \mathcal E_m:=\operatorname{span}\{q_{m,1},\ldots,q_{m,m}\}.
\]
Let $P_m$ be the orthogonal projection from $\mathcal H$ onto
$\mathcal E_m$. Since $q_{m,1},\ldots,q_{m,m}$ form an orthonormal basis
of $\mathcal E_m$,
\begin{equation}
\label{eq:supp-cell-projection}
    P_mh
    =\sum_{i=1}^m\langle h,q_{m,i}\rangle_{\mathcal H}q_{m,i}
    =\sum_{i=1}^m
      \left(\frac1{\Delta t}\int_{I_{m,i}}h(s)\,\dd s\right)\1_{I_{m,i}}.
\end{equation}
By \eqref{eq:supp-cell-projection}, $P_mh$ is the piecewise-constant
approximation of $h$.  For
$h\in C([0,T])$, uniform continuity gives
$\|P_mh-h\|_{\mathcal H}\to0$.  Since continuous functions are dense in
$\mathcal H$ and $\|P_m\|\le1$, $P_mh$ converges to $h$ in $\mathcal H$
for every $h\in\mathcal H$; that is,
\begin{equation}
\label{eq:supp-cell-projection-strong}
    \lim_{m\to\infty}\|P_mh-h\|_{\mathcal H}=0
    \quad\text{for every }h\in\mathcal H.
\end{equation}
The purpose of \eqref{eq:supp-cell-projection-strong} is to approximate
each Wiener-chaos kernel by a kernel depending only on the time grid.
Applying it to elementary tensors and using density and $\|P_m\|\le1$
gives, for every fixed $n\ge1$,
\begin{equation}
\label{eq:supp-tensor-projection-strong}
    \lim_{m\to\infty}
    \|P_m^{\otimes n}g-g\|_{\mathcal H^{\otimes n}}=0
    \quad\text{for every }g\in\mathcal H^{\otimes n}.
\end{equation}

For
$G\in L^2(\Omega,\mathcal G,\mathbb P)$, set
\[
    \mathcal G_m
    :=\sigma\{W(h):h\in\mathcal E_m\}
    =\sigma(Z_1,\ldots,Z_m),
    \qquad
    \Pi_mG:=\E[G\mid\mathcal G_m].
\]
For $G=\E[G]+\sum_{n\ge1}I_n(g_n)$, set
$r_{m,n}:=g_n-P_m^{\otimes n}g_n\perp\mathcal E_m^{\otimes n}$. Then
\begin{equation}
\label{eq:supp-second-quantization}
\begin{aligned}
    \E[I_n(g_n)\mid\mathcal G_m]
    &=I_n(P_m^{\otimes n}g_n)
      +\E[I_n(r_{m,n})\mid\mathcal G_m]
      =I_n(P_m^{\otimes n}g_n),\qquad n\ge1,\\
    \Pi_mG
    &=\E[G]+\sum_{n=1}^{\infty}I_n(P_m^{\otimes n}g_n).
\end{aligned}
\end{equation}
Indeed, $P_m^{\otimes n}g_n\in\mathcal E_m^{\otimes n}$, so
$I_n(P_m^{\otimes n}g_n)$ is $\mathcal G_m$-measurable.  Moreover,
$r_{m,n}$ is orthogonal to $\mathcal E_m^{\otimes n}$.  Extending
$\{q_{m,1},\ldots,q_{m,m}\}$ to an orthonormal basis of $\mathcal H$
shows that $I_n(r_{m,n})$ is orthogonal to
$L^2(\Omega,\mathcal G_m,\mathbb P)$; hence $ \E[I_n(r_{m,n})\mid\mathcal G_m] = 0$.
The operator $\Pi_m$ is a contraction on $L^2(\Omega,\mathcal G,\mathbb P)$.
For $G\in\mathbb D^{1,2}$,
\[
    \|G\|_{1,2}^2
    =(\E[G])^2+
      \sum_{n=1}^{\infty}(1+n)n!\|g_n\|_{\mathcal H^{\otimes n}}^2,
\]
so \eqref{eq:supp-second-quantization} also makes $\Pi_m$ a
contraction on $\mathbb D^{1,2}$.
By \eqref{eq:supp-tensor-projection-strong}, each term converges as
$m\to\infty$. Truncating the series gives $\Pi_mG\to G$ in $L^2(\Omega)$
for $G\in L^2(\Omega,\mathcal G,\mathbb P)$, and in $\mathbb D^{1,2}$
when $G\in\mathbb D^{1,2}$. 

We next identify the ANOVA orders of $\Pi_mF$.  For
$\bm s=(s_1,\ldots,s_n)\in(0,T]^n$, define
\begin{equation}
\label{eq:supp-cell-occupancy}
\begin{aligned}
    i_m(s)
    &:=\min\{i\in1{:}m:s\le t_i\},
      \qquad s\in(0,T],\\
    \kappa_m(\bm s)
    &:=\#\{i_m(s_1),\ldots,i_m(s_n)\}.
\end{aligned}
\end{equation}
Then $s\in I_{m,i_m(s)}$, so $\kappa_m(\bm s)$ counts the distinct
grid intervals containing
$s_1,\ldots,s_n$; set it to zero when any $s_j=0$.
For pairwise distinct coordinates and $n\ge2$,
$\Delta t<\min_{a\ne b}|s_a-s_b|$ implies $\kappa_m(\bm s)=n$.
Since $\kappa_m=1$ on $(0,T]$ for $n=1$,
\begin{equation}
\label{eq:supp-occupancy-limit}
    \lim_{m\to\infty}\kappa_m(\bm s)=n
    \quad\text{for Lebesgue-a.e. }\bm s\in[0,T]^n.
\end{equation}

Since $\mathcal G_m=\sigma(Z_1,\ldots,Z_m)$, every
$G\in L^2(\Omega,\mathcal G_m,\mathbb P)$ is a function of the finite
Gaussian vector $\bm Z=(Z_1,\ldots,Z_m)$ and therefore has a Gaussian ANOVA
decomposition $G=\sum_{u\subseteq1{:}m}G_{u,m}$.  Set
\begin{equation}
\label{eq:supp-generic-anova-variance}
\begin{aligned}
    \sigma_{u,m}^2(G)
    &:=\var{G_{u,m}},\\
    V_k^{(m)}(G)
    &:=\sum_{\substack{u\subseteq1{:}m\\|u|=k}}
       \sigma_{u,m}^2(G),
       \qquad 0\le k\le m,
\end{aligned}
\end{equation}
and define $V_k^{(m)}(G):=0$ for $k>m$.  In particular,
$V_k^{(m)}(F^{(m)})$ is exactly the quantity $V_k^{(m)}$ defined in
\eqref{eq:Vk-finite}.

Write $F=\E[F]+\sum_{n\ge1}I_n(f_n)$ with symmetric kernels $f_n$.
For $\emptyset\ne u\subseteq1{:}m$ and $n\ge|u|$, define
\[
    A_{u,m}^{(n)}
    :=\bigl\{\bm s\in(0,T]^n:
       \{i_m(s_1),\ldots,i_m(s_n)\}=u\bigr\}.
\]
Fix $\bm s=(s_1,\ldots,s_n)\in(0,T]^n$. For each
$\ell=1,\ldots,n$, let $j_\ell:=i_m(s_\ell)$ be the index of the grid
interval containing $s_\ell$, so $s_\ell\in I_{m,j_\ell}$.
Let $\alpha=(\alpha_1,\ldots,\alpha_m)$, where
$\alpha_i:=\#\{\ell\in1{:}n:s_\ell\in I_{m,i}\}$ counts the time
coordinates in the $i$-th grid interval. Then
\[
    \bm s\in A_{u,m}^{(n)}
    \quad\Longleftrightarrow\quad
    \{j_1,\ldots,j_n\}=u
    \quad\Longleftrightarrow\quad
    \operatorname{supp}(\alpha)=u.
\]
Every point in $I_{m,j_1}\times\cdots\times I_{m,j_n}$ has the same
grid indices and the same vector $\alpha$. Thus
$\1_{A_{u,m}^{(n)}}$ is identically one on this product of intervals
when $\operatorname{supp}(\alpha)=u$, and zero otherwise.
The corresponding tensor $q_{m,j_1}\otimes\cdots\otimes q_{m,j_n}$
is supported on this product. Since the $q_{m,i}$ are orthonormal and
$W(q_{m,i})=Z_i$, the Wiener--It\^o--Hermite identity gives
\[
    I_n(q_{m,j_1}\otimes\cdots\otimes q_{m,j_n})
    =\alpha!H_\alpha(\bm Z).
\]
As $\bm s$ ranges over $(0,T]^n$, these products of intervals
partition the domain, and $P_m^{\otimes n}f_n$ is a linear combination
of their tensor basis functions. Multiplication by
$\1_{A_{u,m}^{(n)}}$ therefore retains exactly the tensor terms with
$\operatorname{supp}(\alpha)=u$. The preceding identity and
Lemma~\ref{lem:anova_hermite} give the ANOVA decomposition
\[
    (\Pi_mF)_{u,m}
    =\sum_{n=|u|}^{\infty}
      I_n\!\left(\1_{A_{u,m}^{(n)}}P_m^{\otimes n}f_n\right),
    \qquad \emptyset\ne u\subseteq1{:}m.
\]
Orthogonality of distinct Wiener chaoses and the Wiener--It\^o isometry
give
\[
\begin{aligned}
    \sigma_{u,m}^2(\Pi_mF)
    &=\sum_{n=|u|}^{\infty}
      \E\!\left[
      I_n\!\left(\1_{A_{u,m}^{(n)}}P_m^{\otimes n}f_n\right)^2
      \right]=\sum_{n=|u|}^{\infty}n!
      \int_{A_{u,m}^{(n)}}
      |P_m^{\otimes n}f_n(\bm s)|^2\,\dd\bm s.
\end{aligned}
\]
Moreover, for fixed $n$ and $k$, the sets $A_{u,m}^{(n)}$ with
$|u|=k$ are disjoint and their union is
$\{\bm s:\kappa_m(\bm s)=k\}$.  Consequently, for every $k\ge1$,
\begin{equation}
\label{eq:supp-fixed-order-occupancy}
\begin{aligned}
    V_k^{(m)}(\Pi_mF)
    &=\sum_{\substack{u\subseteq1{:}m\\|u|=k}}
      \sigma_{u,m}^2(\Pi_mF)=\sum_{n=k}^{\infty}n!
      \sum_{\substack{u\subseteq1{:}m\\|u|=k}}
      \int_{A_{u,m}^{(n)}}
      |P_m^{\otimes n}f_n(\bm s)|^2\,\dd\bm s\\
    &=\sum_{n=k}^{\infty}n!
      \int_{[0,T]^n}
      \1_{\{\kappa_m(\bm s)=k\}}
      |P_m^{\otimes n}f_n(\bm s)|^2\,\dd\bm s.
\end{aligned}
\end{equation}

By \eqref{eq:supp-tensor-projection-strong} and the Cauchy--Schwarz
inequality,
\[
\begin{aligned}
    &\bigl\||P_m^{\otimes n}f_n|^2-|f_n|^2\bigr\|_{L^1([0,T]^n)}\le
      \|P_m^{\otimes n}f_n-f_n\|_{\mathcal H^{\otimes n}}
      \bigl(\|P_m^{\otimes n}f_n\|_{\mathcal H^{\otimes n}}
            +\|f_n\|_{\mathcal H^{\otimes n}}\bigr)
      \rightarrow0.
\end{aligned}
\]
Together with \eqref{eq:supp-occupancy-limit}, this implies, for fixed
$n$ and $k$,
\begin{equation}
\label{eq:supp-fixed-chaos-occupancy-limit}
    \int\1_{\{\kappa_m=k\}}|P_m^{\otimes n}f_n|^2
    \longrightarrow
    \1_{\{n=k\}}\|f_n\|_{\mathcal H^{\otimes n}}^2,
\end{equation}
Here and below, integrals involving $f_n$ are over $[0,T]^n$
with respect to Lebesgue measure. The preceding $L^1$ estimate allows
replacement of $|P_m^{\otimes n}f_n|^2$ by $|f_n|^2$; dominated convergence
then gives \eqref{eq:supp-fixed-chaos-occupancy-limit}.

For fixed-order variances, the terms with $n>N$ in
\eqref{eq:supp-fixed-order-occupancy} are bounded, uniformly in $m$, by
\[
    \sum_{n>N}n!\|P_m^{\otimes n}f_n\|_{\mathcal H^{\otimes n}}^2
    \le\sum_{n>N}n!\|f_n\|_{\mathcal H^{\otimes n}}^2,
\]
which tends to zero because $F\in L^2(\Omega)$.  Applying
\eqref{eq:supp-fixed-chaos-occupancy-limit} to the finitely many terms
$n\le N$ and then letting $N\to\infty$ proves
\begin{equation}
\label{eq:supp-projected-fixed-order-limit}
    V_k^{(m)}(\Pi_mF)
    \longrightarrow k!\|f_k\|_{\mathcal H^{\otimes k}}^2
    =V_k^{(\infty)}(F),
    \qquad k\ge1.
\end{equation}

It remains to transfer this result from $\Pi_mF$ to $F^{(m)}$.  Because
$F^{(m)}$ is $\mathcal G_m$-measurable,
\begin{equation}
\label{eq:supp-projection-transfer}
    F^{(m)}-\Pi_mF=\Pi_m(F^{(m)}-F),
    \qquad
    \|F^{(m)}-\Pi_mF\|_2\le\|F^{(m)}-F\|_2\longrightarrow0.
\end{equation}
The orthogonality of the ANOVA components and the Cauchy--Schwarz
inequality give
\[
\begin{aligned}
    &|V_k^{(m)}(F^{(m)})-V_k^{(m)}(\Pi_mF)|\\
    &\quad\le
      \left(\sqrt{V_k^{(m)}(F^{(m)})}
            +\sqrt{V_k^{(m)}(\Pi_mF)}\right)
      \sqrt{V_k^{(m)}(F^{(m)}-\Pi_mF)}\\
    &\quad\le
      \bigl(\|F^{(m)}\|_2+\|\Pi_mF\|_2\bigr)
      \|F^{(m)}-\Pi_mF\|_2
      \longrightarrow0.
\end{aligned}
\]
Combining this with \eqref{eq:supp-projected-fixed-order-limit} proves
the fixed-order conclusion.

Since $F^{(m)}\to F$ in $L^2(\Omega)$,
$\var{F^{(m)}}\to\sigma_\infty^2>0$, so the variances are positive
for all sufficiently large $m$.
For $0<\varepsilon'<\varepsilon<1$, let $s=s_{\varepsilon'}^{(\infty)}$.
The variance decomposition and $\varepsilon'>0$ imply $s<\infty$.
Summing the limits for $k=1,\ldots,s$ gives
\[
\begin{aligned}
    &\sum_{k=1}^sV_k^{(m)}(F^{(m)})
      -(1-\varepsilon)\var{F^{(m)}}\\
    &\qquad\longrightarrow
      \sum_{k=1}^sV_k^{(\infty)}(F)
      -(1-\varepsilon)\sigma_\infty^2
      \ge(\varepsilon-\varepsilon')\sigma_\infty^2>0.
\end{aligned}
\]
Thus $d_{\rm sup}^{(m)}(\varepsilon)\le s$ for all sufficiently
large $m$.

Suppose now that the additional $\mathbb D^{1,2}$ convergence in
Theorem~\ref{thm:qualitative-effective-dimension} holds.
For $G\in L^2(\Omega,\mathcal G_m,\mathbb P)$, set
\[
    N_m(G):=\sum_{\emptyset\ne u\subseteq1{:}m}|u|\sigma_{u,m}^2(G).
\]
Weighting each Hermite term by its support size gives, for
$F\in\mathbb D^{1,2}$,
\begin{equation}\label{eq:supp-mean-occupancy}
    N_m(\Pi_mF)
    =\sum_{n=1}^{\infty}n!
      \int_{[0,T]^n}
      \kappa_m(\bm s)
      |P_m^{\otimes n}f_n(\bm s)|^2\,\dd\bm s.
\end{equation}
Since
$1\le\kappa_m\le n$, the fixed-$n$ argument above and
\eqref{eq:supp-occupancy-limit} give
\[
    \int\kappa_m|P_m^{\otimes n}f_n|^2
    \longrightarrow n\|f_n\|_{\mathcal H^{\otimes n}}^2.
\]
The tail of \eqref{eq:supp-mean-occupancy} is bounded uniformly in
$m$ by $ \sum_{n>N}n\,n!\|f_n\|_{\mathcal H^{\otimes n}}^2,$
which tends to zero as $N\to\infty$ because $F\in\mathbb D^{1,2}$.
Truncating the sum therefore gives
\begin{equation}
\label{eq:supp-projected-mean-limit}
    N_m(\Pi_mF)
    \longrightarrow
    \sum_{n=1}^{\infty}n\,n!\|f_n\|_{\mathcal H^{\otimes n}}^2
    =\E[\|DF\|_{\mathcal H}^2].
\end{equation}

To compare $N_m(F^{(m)})$ and $N_m(\Pi_mF)$, let
$G\in\mathbb D^{1,2}\cap L^2(\Omega,\mathcal G_m,\mathbb P)$ and write
$G=\sum_{\alpha\in\mathbb N_0^m}c_\alpha H_\alpha(\bm Z)$.
Since $|\operatorname{supp}(\alpha)|
=\sum_{j=1}^m\1_{\{\alpha_j>0\}}
\le\sum_{j=1}^m\alpha_j=|\alpha|$,
\begin{equation}
\label{eq:supp-mean-derivative-domination}
\begin{aligned}
    N_m(G)
    &=\sum_{\alpha\in\mathbb N_0^m}
      |\operatorname{supp}(\alpha)|\frac{c_\alpha^2}{\alpha!}\le\sum_{\alpha\in\mathbb N_0^m}
      |\alpha|\frac{c_\alpha^2}{\alpha!}
      =\E[\|DG\|_{\mathcal H}^2].
\end{aligned}
\end{equation}
For $G,H\in L^2(\Omega,\mathcal G_m,\mathbb P)$, the triangle
inequality for the seminorm $N_m^{1/2}$ gives
\begin{equation}
\label{eq:supp-mean-transfer-inequality}
    |N_m(G)-N_m(H)|
    \le
    \sqrt{N_m(G-H)}\bigl(\sqrt{N_m(G)}+\sqrt{N_m(H)}\bigr).
\end{equation}
By \eqref{eq:supp-projection-transfer}, contraction of $\Pi_m$ on
$\mathbb D^{1,2}$, and \eqref{eq:supp-mean-derivative-domination},
\[
    N_m(F^{(m)}-\Pi_mF)
    \le\E[\|D\Pi_m(F^{(m)}-F)\|_{\mathcal H}^2]
    \le\|F^{(m)}-F\|_{1,2}^2
    \longrightarrow0.
\]
Equation \eqref{eq:supp-projected-mean-limit} bounds
$N_m(\Pi_mF)$. The triangle inequality for $N_m^{1/2}$ also bounds
$N_m(F^{(m)})$.  Hence
\eqref{eq:supp-mean-transfer-inequality} and
\eqref{eq:supp-projected-mean-limit} imply
\[
    N_m(F^{(m)})\longrightarrow\E[\|DF\|_{\mathcal H}^2].
\]
Dividing by
$\var{F^{(m)}}\to\var{F}>0$ proves the asserted mean-dimension limit.
\end{proof}

\subsection{Proof of Corollary~\ref{cor:lipschitz-payoff}}
\label{sec:supp-lipschitz-payoff}

\begin{proof}
Set $F^{(m)}:=f(\widetilde X_{t_m})$ and $F:=f(X_T)$.
The EM strong convergence theorem
\cite[Theorem~10.2.2]{kloeden1992numerical} and the Lipschitz continuity
of $f$ give
\[
    \|F^{(m)}-F\|_{L^2(\Omega)}
    \le L_f\|\widetilde X_{t_m}-X_T\|_{L^2(\Omega)}
    \longrightarrow0,
\]
where $L_f$ is a Lipschitz constant of $f$.  Thus part~\ref{en:super dim} of
Theorem~\ref{thm:qualitative-effective-dimension} applies.

Under the additional derivative assumptions, the equations
\eqref{eq:app-first-malliavin} and \eqref{eq:app-em-first-malliavin} hold;
see \cite[Theorem~2.2.1]{nualart2006Malliavin} for the exact solution.
Their solutions have uniform fourth-moment bounds by the state moment bounds,
linear growth of $\sigma$, and boundedness of the first spatial derivatives.
Use $\eta$ and $\widehat X$ defined before
\eqref{eq:app-continuous-em-strong-rate} in the proof of
Proposition~\ref{prop:main-analytic-inputs}, and set
\[
    \varepsilon_m
    :=\sum_{g\in\{b,\sigma\}}\int_0^T
    \bigl\|\partial_xg(\eta(u),\widehat X_{\eta(u)})
          -\partial_xg(u,X_u)\bigr\|_{L^4(\Omega)}^2\,\dd u.
\]
State convergence and the bounded continuity of $\partial_xg$ imply
$\varepsilon_m\to0$ by dominated convergence. The bounds
\eqref{eq:app-first-cell-derivative-error} and
\eqref{eq:app-exact-first-derivative-increment}, with $p=2$, remain valid
by the state strong error, the stated regularity of $\sigma$, and the
derivative moment bounds. Subtracting \eqref{eq:app-first-malliavin} from
\eqref{eq:app-em-first-malliavin} and applying H\"older's inequality, BDG,
and Gronwall, using the fourth-moment bounds, therefore gives
\begin{equation}\label{eq:cor-bdg-gronwall}
    \E[\|D\widetilde X_{t_m}-DX_T\|_{\mathcal H}^2]
    \le C(\Delta t+\varepsilon_m)\longrightarrow0.
\end{equation}
Together with state convergence, this proves
$\widetilde X_{t_m}\to X_T$ in $\mathbb D^{1,2}$.

Let $g$ be the bounded representative of $f_{\rm w}'$, and let $A$ be
its finite set of discontinuities. The chain rule and locality
\cite[Propositions~1.2.3--1.2.4 and~1.3.16]{nualart2006Malliavin} give
$D f(Y)=g(Y)DY$ and $\1_{\{Y\in A\}}DY=0$ for
$Y=X_T$ or $Y=\widetilde X_{t_m}$. Hence
\[
\begin{aligned}
    DF^{(m)}-DF
    &={}g(\widetilde X_{t_m})
       (D\widetilde X_{t_m}-DX_T)+
       \bigl(g(\widetilde X_{t_m})-g(X_T)\bigr)DX_T.
\end{aligned}
\]
The first term tends to zero in $L^2(\Omega;\mathcal H)$ by
\eqref{eq:cor-bdg-gronwall} and boundedness of $g$.
For the second term, $g(\widetilde X_{t_m})\to g(X_T)$ in probability
on $\{X_T\notin A\}$, while $DX_T=0$ on $\{X_T\in A\}$ by locality.
Its $\mathcal H$-norm is bounded by
$2\|g\|_\infty\|DX_T\|_{\mathcal H}\in L^2(\Omega)$, so dominated
convergence gives the same conclusion. Therefore
$\|F^{(m)}-F\|_{1,2}\to0$, and part~\ref{en:mean dim} applies.
\end{proof}

\section{Computational details for the overdamped Langevin example}
\label{sec:supp-numerical-effective-dimensions}

We describe the calculations of the limiting mean dimension, 
mean dimension, and first-order ANOVA variance reported in
Section~\ref{sec:numerical-langevin}.

\subsection{Limiting mean dimension}
\label{sm: continuous mean dimension}

For the Langevin equation \eqref{eq:nonlinear-numerical-sde}, write
$b(x)=-x/\sqrt{1+x^2}+4x/(1+x^2)^2$, $\sigma=1/2$, and
$f(x)=1+\frac12\tanh(x)$. Its generator is
$\mathcal L v=b\,\partial_xv+\frac18\partial_{xx}v$.
We first compute the moments of $f(X_1)$ and its squared Malliavin derivative,
then form their ratio.

Let $X^x$ solve the SDE from $X_0^x=x$, and let
$\mathcal J_t^x:=\partial_xX_t^x$. For $X=X^0$ and
$\mathcal J=\mathcal J^0$, differentiating the SDE gives
$\dd\mathcal J_t=b'(X_t)\mathcal J_t\,\dd t$, $\mathcal J_0=1$, and
$D_sX_t=\frac12\mathcal J_t/\mathcal J_s$ for $s\le t$.
Thus the auxiliary state
\begin{equation}
\label{eq:supp-nonlinear-continuous-energy-state}
    R_t:=\int_0^t(D_sX_t)^2\,\dd s
    =\mathcal J_t^2\int_0^t\frac{1}{4\mathcal J_s^2}\,\dd s
\end{equation}
satisfies, by the product rule,
\begin{equation}
\label{eq:supp-nonlinear-continuous-energy-sde}
    \dd R_t=\left(2b'(X_t)R_t+\frac14\right)\dd t,
    \qquad R_0=0.
\end{equation}
The Malliavin chain rule then yields
$\E[\|Df(X_1)\|_{L^2(0,1)}^2]=\E[f'(X_1)^2R_1]$.

To compute these expectations, set
$u_q(\tau,x):=\E[f(X_\tau^x)^q]$ for $q=1,2$.
For the joint process $(X,R)$ started from $(x,r)$, the function
$w(\tau,x,r):=\E_{x,r}[f'(X_\tau)^2R_\tau]$ is affine in $r$ by
\eqref{eq:supp-nonlinear-continuous-energy-sde}. Substituting
$w(\tau,x,r)=a(\tau,x)r+c(\tau,x)$ into its backward Kolmogorov equation
gives the following system, together with the moment equations:
\begin{equation}
\label{eq:supp-nonlinear-continuous-energy-pde}
\begin{aligned}
    \partial_\tau u_q
    &=\mathcal Lu_q,
      &u_q(0,x)&=f(x)^q,\qquad q=1,2,\\
    \partial_\tau a
    &=\mathcal La+2b'a,
      &a(0,x)&=f'(x)^2,\\
    \partial_\tau c
    &=\mathcal Lc+\frac14a,
      &c(0,x)&=0.
\end{aligned}
\end{equation}
We solve for $u_1,u_2$, and $a$ first, and then for $c$ using $a/4$ as
the source term. Since $(X_0,R_0)=(0,0)$, the required quantities are
\[
\begin{aligned}
    \E[f(X_1)]&=u_1(1,0),\\
    \var{f(X_1)}&=u_2(1,0)-u_1(1,0)^2,\\
    \E[\|Df(X_1)\|_{L^2(0,1)}^2]&=c(1,0),\\
    d_{\rm mean}^{(\infty)}
    &=\frac{c(1,0)}{u_2(1,0)-u_1(1,0)^2}.
\end{aligned}
\]

The PDEs are discretized by centered spatial differences and
Crank--Nicolson time stepping; see \cite[Chapter~2]{morton2005numerical}.
We use $[-8,8]$ with homogeneous Dirichlet numerical boundary values and
the two grids below. For each continuous quantity $\mathcal Q$, including
the first-order variance computed later, second-order Richardson
extrapolation \cite{richardson1927deferred} gives
\begin{equation}
\label{eq:supp-continuous-richardson}
\begin{gathered}
    (\Delta x_{\rm c},\Delta\tau_{\rm c})=(0.005,1/4096),
    \qquad
    (\Delta x_{\rm f},\Delta\tau_{\rm f})=(0.0025,1/8192),\\
    \mathcal Q_{\rm R}
    :=\frac{4\mathcal Q_{\rm f}-\mathcal Q_{\rm c}}{3},
\end{gathered}
\end{equation}
where $\mathcal Q_{\rm c}$ and $\mathcal Q_{\rm f}$ are its coarse- and
fine-grid values. Applying this rule separately to the four quantities
above gives \eqref{eq:nonlinear-continuous-mean-dimension-value}.

\subsection{Mean dimension}
\label{sec:supp-finite-grid-mean-dimension}

Let $h=1/m$ and define
$\Psi_h(x,z):=x+h b(x)+\frac12\sqrt h\,z$.
For independent standard normal variables $(Z_j)_{j\ge1}$, the EM
approximation from $x$ is
\[
    \widetilde X_0^{x,h}=x,\qquad
    \widetilde X_{(\ell+1)h}^{x,h}
    =\Psi_h(\widetilde X_{\ell h}^{x,h},Z_{\ell+1}),
    \quad \ell=0,\ldots,m-1.
\]
Set $F_r^x:=f(\widetilde X_{rh}^{x,h})$ for $0\le r\le m$.
We first compute its moments and squared derivatives through
\[
\begin{aligned}
    U_{q,r}(x)&:=\E[(F_r^x)^q],\qquad q=1,2,\\
    A_r(x)&:=\E[(\partial_xF_r^x)^2],\\
    C_r(x)&:=\sum_{j=1}^r\E[(\partial_{Z_j}F_r^x)^2].
\end{aligned}
\]
Starting from $U_{q,0}=f^q$, $A_0=(f')^2$, and $C_0=0$, the Markov
property and the chain rule give, for $r=0,\ldots,m-1$ and $Z\sim N(0,1)$,
\begin{equation}
\label{eq:supp-finite-grid-backward-recursions}
\begin{aligned}
    U_{q,r+1}(x)
    &=\E[U_{q,r}(\Psi_h(x,Z))],\\
    A_{r+1}(x)
    &=(1+h b'(x))^2\E[A_r(\Psi_h(x,Z))],\\
    C_{r+1}(x)
    &=\E[C_r(\Psi_h(x,Z))]
      +\frac h4\E[A_r(\Psi_h(x,Z))].
\end{aligned}
\end{equation}
In the last recursion, the first term is
$\E[C_r(\Psi_h(x,Z_1))]
=\sum_{j=2}^{r+1}\E[(\partial_{Z_j}F_{r+1}^x)^2]$,
corresponding to $Z_2,\ldots,Z_{r+1}$, and the second term is
$\frac h4\E[A_r(\Psi_h(x,Z_1))]
=\E[(\partial_{Z_1}F_{r+1}^x)^2]$,
corresponding to $Z_1$. After $m$ steps, the variance and derivative sum are
\begin{equation}
\label{eq:supp-finite-grid-variance-energy}
    \sigma_m^2=U_{2,m}(0)-U_{1,m}(0)^2,
    \qquad Q_m=C_m(0).
\end{equation}
We evaluate the one-dimensional expectations by 12-point Gauss--Hermite
quadrature normalized for $N(0,1)$, using cubic interpolation on $[-8,8]$
with spatial mesh width $0.005$. The same grid and quadrature are used for
the first-order variance below.

The mean dimension requires the ANOVA numerator $N_m$, rather than
$Q_m$. To recover it, we estimate the difference $Q_m-N_m=O(h)$ in
\eqref{eq:mean-numerator-energy-gap}. Draw $J$ uniformly from $1{:}m$,
independently of $\bm Z$, and let $\bm Z_{-J}$ denote $\bm Z$ with its
$J$-th coordinate deleted. Define
\begin{equation}
\label{eq:supp-numerical-random-coordinate-gap}
    \delta_m(J,\bm Z_{-J})
    :=m\left\{
      \E[(\partial_JF^{(m)})^2\mid\bm Z_{-J}]
      -\var{F^{(m)}\mid\bm Z_{-J}}
    \right\}.
\end{equation}
The definition of $Q_m$ and the identity
\eqref{eq:mean-total-effect} imply
\[
    \E[\delta_m]=Q_m-N_m,\qquad
    d_{\rm mean}^{(m)}
    =\frac{Q_m-\E[\delta_m]}{\sigma_m^2}.
\]
For each fixed $(J,\bm Z_{-J})$, we integrate over $Z_J$ by the same
Gauss--Hermite rule and compute $\partial_JF^{(m)}$ by differentiating the
EM recursion. Averaging these conditional differences over $2^{16}$
independent realizations of $(J,\bm Z_{-J})$ estimates $\E[\delta_m]$.
Substitution into the preceding ratio gives the reported mean dimension;
its Monte Carlo standard error is that of the estimated difference divided
by $\sigma_m^2$. For $m\in\{2^3,2^4,\ldots,2^{12}\}$, halving the spatial
mesh width and increasing the quadrature order from 12 to 16 changes
$Q_m/\sigma_m^2$ by at most $2.05\times10^{-5}$.

For the reference expectations used in the RMSE plots, we
apply the same moment recursion with spatial mesh width $0.0025$ and
16-point Gauss--Hermite quadrature.

\subsection{First-order variance}
\label{sec:supp-first-order-variance}

For each finite grid, the first-order ANOVA variance is
$V_1^{(m)}=\sum_{i=1}^m\var{\E[F^{(m)}(\bm Z)\mid Z_i]}$.
To compute the conditional expectations, first evaluate the backward
value functions
\[
    v_m(x):=f(x),\qquad
    v_{i-1}(x):=\E[v_i(\Psi_h(x,Z))],
    \quad i=m,\ldots,1.
\]
Next propagate the laws $\mu_i$ of $\widetilde X_{ih}^{0,h}$ forward
from $\mu_0=\delta_0$ using the same EM transition. Combining the backward
functions with the forward laws gives
\begin{equation}
\label{eq:supp-first-order-conditional-function}
    g_i(z):=\int_{\R}v_i(\Psi_h(x,z))\,\mu_{i-1}(\dd x)
    =\E[F^{(m)}(\bm Z)\mid Z_i=z].
\end{equation}
Here $v_i$ averages the increments after step $i$, and $\mu_{i-1}$
averages those before it, leaving $Z_i=z$ fixed. Thus only one-dimensional
integrals remain. With the normalized Gauss--Hermite nodes and weights
$(z_\ell,w_\ell)_{\ell=1}^{12}$, we obtain
\begin{equation}
\label{eq:supp-first-order-variance-quadrature}
    V_1^{(m)}
    \approx\sum_{i=1}^m\left\{
      \sum_{\ell=1}^{12}w_\ell g_i(z_\ell)^2
      -\left(\sum_{\ell=1}^{12}w_\ell g_i(z_\ell)\right)^2
    \right\}.
\end{equation}
The forward propagation uses the transpose of the discrete backward
operator, so both calculations use the same quadrature and interpolation.

For the limiting first-order variance, define
$a_1(\tau,x):=\E[f'(X_\tau^x)\mathcal J_\tau^x]$.
Since $\mathcal J_\tau^x=\exp(\int_0^\tau b'(X_s^x)\,\dd s)$, the
Feynman--Kac formula gives
\begin{equation}
\label{eq:supp-continuous-first-order-backward}
    \partial_\tau a_1=\mathcal La_1+b'a_1,
    \qquad a_1(0,x)=f'(x).
\end{equation}
We first solve this backward equation, and then propagate the law
$\mu_t$ of $X_t=X_t^0$ by the forward equation
$\partial_t\mu_t=\mathcal L^*\mu_t$, $\mu_0=\delta_0$, in the distributional
sense. For almost every $t\in[0,1]$, the Markov property and
$D_tX_1=\frac12\mathcal J_1^0/\mathcal J_t^0$ give
\[
    \kappa(t):=\E[D_tf(X_1)]
    =\frac12\int_{\R}a_1(1-t,x)\,\mu_t(\dd x).
\]
Finally, \eqref{eq:cont_var} with $k=1$ yields $  V_1^{(\infty)}=\int_0^1\kappa(t)^2\,\dd t.$

We use the PDE discretization from
Appendix~\ref{sm: continuous mean dimension}, with the transpose of the
zero-reaction backward update for the forward law. After evaluating
$\kappa$ at each time level, we integrate its square by the trapezoidal
rule and apply \eqref{eq:supp-continuous-richardson}. This gives
$V_1^{(\infty)}\approx0.0855000$, as reported together with the
values in Table~\ref{tab:nonlinear-first-order-variance}.

\bibliographystyle{siamplain}
\bibliography{references}
\end{document}